\documentclass[journal]{IEEEtran}
\usepackage{amsmath,amssymb,amsfonts}
\usepackage{array,booktabs,xcolor}
\usepackage{graphicx}
\usepackage{cite}
\usepackage{url}
\usepackage[hidelinks]{hyperref}
\usepackage{orcidlink}
\usepackage{tikz,pgfplots}
\usetikzlibrary{shapes.geometric,positioning,fit,backgrounds,arrows.meta}
\usepgfplotslibrary{groupplots}
\pgfplotsset{compat=1.18}
\usepackage[hidelinks]{hyperref}
\newtheorem{lemma}{Lemma}

\newcommand{\Hh}{\mathsf{H}}
\begin{document}
\bstctlcite{IEEEexample:BSTcontrol}

\title{Track-Gated Mismatched Filtering for Weak-Target Detection in AFDM Vehicular ISAC}

\author{Omar~Alnaseri\,\orcidlink{0000-0002-7246-3974},~\IEEEmembership{Senior Member,~IEEE,}
        Yassine~Himeur\,\orcidlink{0000-0001-8904-5587},~\IEEEmembership{Senior Member,~IEEE,}
        and~Shadi~Atalla\,\orcidlink{0000-0003-3017-9243},~\IEEEmembership{Senior Member,~IEEE}%
\thanks{O. Alnaseri is with the Department of Electrical Engineering, Baden-Wuerttemberg Cooperative State University, Friedrichshafen, Germany (e-mail: alnaseri.omar@dozent.dhbw-ravensburg.de).}%
\thanks{Y. Himeur and S. Atalla are with the College of Engineering and Information Technology, University of Dubai, Dubai, United Arab Emirates.}%
\thanks{Corresponding author: Omar Alnaseri.}}

\markboth{IEEE Transactions on Vehicular Technology}%
{Alnaseri \MakeLowercase{\textit{et al.}}: Track-Gated Mismatched Filtering for Weak Targets in AFDM Vehicular Sensing}

\maketitle

\begin{abstract}
In affine frequency division multiplexing (AFDM) for integrated sensing and communication, random data generate sidelobes that hide a weak target close to a strong one. Since the monostatic receiver knows the transmitted block, a mismatched filter can null the response of the strong target in a region of interest, so that its leakage and data sidelobes are removed without estimating it, with a small signal-to-noise ratio (SNR) loss. In the present work, we show that the leakage of an off-grid strong target does not depend on the modulation, so that the transmitter techniques that reshape the data sidelobes do not reduce it, and that a null set with half-cell spacing is required. We derive the SNR loss of the filter and restrict its null set to the gates predicted by the tracker. With 512-symbol 16-QAM blocks, the loss is reduced from 2.3 to 0.45~dB, and a target 26~dB weaker than the strong one, at the centre of a cell, is detected with a probability of 0.88, whereas the matched filter, receive windows, reciprocal filters and a neural network do not exceed 0.06. Over 64 coherent blocks, the gated filter detects targets 7 to 11~dB weaker than a windowed matched filter. For a vehicle with several unresolved scatterers, its performance does not depend on their number, unlike that of a greedy cancellation, if the weak target is more than one cell away. A projected maximum-likelihood stage estimates the weak target within 1.3 times the Cram\'er-Rao bound.
\end{abstract}


\section{Introduction}\label{sec:intro}
\IEEEPARstart{I}{n} vehicular networks, integrated sensing and communication (ISAC) allows a vehicle to detect the surrounding road users with the same waveform that carries its data \cite{liu2022isac}. Affine frequency division multiplexing (AFDM), that multiplexes the data on chirps, has been proposed for doubly dispersive channels, where it achieves full diversity \cite{bemani2023}, and it has been evaluated for ISAC in \cite{bemani2024,ni2025isac}. In a monostatic system the transmitter and the sensing receiver are co-located, so that the receiver knows the transmitted block, and the targets are detected on the cross-ambiguity function between the echo and the block.

The ambiguity function of a block that carries random data has a mean, that depends only on the second-order statistics of the block, and a random part, the data sidelobes, whose power in each delay-Doppler cell is of the order of $1/N$ for a block of $N$ symbols \cite{liu2025iceberg,zhang2025daf}; the ambiguity function of AFDM has been analyzed in \cite{yin2026,ni2026,ni2025}. A weak target close to a strong one, for instance a pedestrian or a motorcycle next to a truck, is hidden by the data sidelobes of the strong target, that are at $-28.4$~dB per cell for 16-QAM and $N=512$, so that the matched filter (MF) detects a target 20~dB weaker with a probability of only 0.52, even when the strong target is on the grid. Transmitter techniques, such as constellation shaping \cite{du2024pcs} and the perturbation or the rotation of the AFDM chirps \cite{cui2026c2,cui2026plim,meng2026}, reshape the data sidelobes at the cost of rate, side information or bit error rate (BER). Peak-to-average power ratio (PAPR) reduction, e.g., by cyclic shift phase rotation \cite{alnaseri2025}, also modifies the block; since the receiver knows the transmitted block, a receiver filter can be combined with it. At the receiver, the reciprocal filter and its regularized version remove the data sidelobes in delay \cite{keskin2025}, the strong target can be estimated and cancelled since its waveform is known, as in the CLEAN algorithm \cite{hogbom1974}, and a learned detector can be trained on the range-Doppler map \cite{dualwincnn2025}.

Mismatched filters, that trade a small SNR loss for lower range sidelobes, are classical in radar \cite{ackroyd1973,stoica2008}, and adaptive pulse compression estimates from the received data, for each range cell, a filter that suppresses the sidelobes of the neighbouring targets \cite{blunt2006}; the use of prior knowledge of the scene to design the receiver is the subject of knowledge-aided radar \cite{guerci2006}. Two recent works design or analyze mismatched filters for ranging with communication signals. In \cite{yang2026roimmf}, a region-of-interest mismatched filter suppresses the data-dependent sidelobes of a payload-based OFDM block in a prescribed delay region, with a closed form whose complexity scales with the size of the region, and attains a ranging accuracy that does not depend on the constellation. In \cite{zhang2026snrmmf}, the receiver of a bistatic OFDM system correlates the echo with the demodulated symbols, so that the filter is mismatched by the decision errors, and the expected sidelobe and mainlobe levels are derived as a function of the SNR. In the monostatic case the block is known exactly, so that the mismatch is designed, and the regularization of the filter depends on the SNR of the strong target rather than on the error rate of the demodulator. The works that address the data sidelobes or the masking of a weak target are compared with the present one in Table~\ref{tab:lit}.

\begin{table*}[t]
\centering
\caption{Comparison of the Present Work With the Literature on Data Sidelobes and Weak-Target Masking in ISAC}\label{tab:lit}
\vspace{2mm}
\footnotesize\setlength{\tabcolsep}{3.2pt}
\begin{tabular}{@{}lllllccccl@{}}
\toprule
Ref. & Waveform & Side & Technique & Domain & Off-grid & Extended & Weak-target & Target & Price of the gain\\
 & & & & & target & target & masking & prior & \\
\midrule
\cite{liu2025iceberg} & Random & -- & Analysis, pulse shaping & Delay & -- & -- & $\circ$ & -- & Analysis\\
\cite{zhang2025daf} & Random & -- & Analysis of the discrete AF & D-D & -- & -- & -- & -- & Analysis\\
\cite{yin2026} & AFDM & -- & Analysis of the AF & D-D & $\circ$ & -- & -- & -- & Analysis\\
\cite{ni2025,ni2026} & AFDM & Tx & Analysis of the AF, choice of $c_1$ & D-D & $\circ$ & -- & \checkmark & $\circ$ & Guard intervals\\
\cite{du2024pcs} & OFDM & Tx & Probabilistic constellation shaping & Delay$^a$ & -- & -- & $\circ$ & -- & Achievable rate\\
\cite{cui2026c2} & AFDM & Tx & Perturbation of $c_2$ & Delay & -- & -- & -- & -- & BER\\
\cite{cui2026plim} & AFDM & Tx & Phase rotation with index modulation & D-D & -- & -- & $\circ$ & -- & Rate (phase bits)\\
\cite{meng2026} & AFDM & Tx & AF shaping with PAPR control & D-D & -- & -- & $\circ$ & -- & Side information\\
\cite{blunt2006} & Any & Rx & Adaptive pulse compression & Delay & -- & -- & \checkmark & -- & Iterative, per cell\\
\cite{keskin2025} & OFDM & Rx & Reciprocal and LMMSE filters & D-D & -- & -- & \checkmark & -- & Noise enhancement\\
\cite{hogbom1974} & Any & Rx & Iterative cancellation (CLEAN) & D-D & -- & -- & \checkmark & -- & Iterative search\\
\cite{dualwincnn2025} & OFDM & Rx & CNN on two windowed maps$^b$ & D-D & \checkmark & -- & $\circ$ & -- & Training data\\
\cite{yang2026roimmf} & OFDM & Rx & Region-of-interest mismatched filter & Delay & \checkmark & -- & $\circ$ & $\circ$ & Filter per block\\
\cite{zhang2026snrmmf} & OFDM, bistatic & Rx & Analysis of decision-directed MF & Delay & -- & -- & -- & -- & Analysis\\
\midrule
This work & AFDM & Rx & Track-gated mismatched filter & D-D & \checkmark & \checkmark & \checkmark & \checkmark & Filter per block and track\\
\bottomrule
\end{tabular}

\smallskip
\footnotesize AF: ambiguity function; D-D: delay and Doppler. \checkmark: analyzed or designed for; $\circ$: in simulations or as a motivation only (for the target prior: predicted ranges and velocities in \cite{ni2026}, a region of interest from the geometry or from a search in \cite{yang2026roimmf}); --: not considered. $^a$ The AF is modelled in delay and Doppler, and its variance is analyzed in the zero-Doppler cut. $^b$ The network estimates the number of targets.
\end{table*}

However, the strong target of a vehicular scenario is in general not on the delay-Doppler grid, and it is extended, since a vehicle is made of several scatterers that are not resolved. The leakage of an off-grid strong target, the SNR loss of a mismatched filter that has to null a region in delay and Doppler, and the comparison with the cancellation of an extended strong target have not been investigated yet for AFDM. Moreover, the tracker of the sensing receiver predicts where the weak targets are expected; a prediction of the ranges and velocities of a strong and a weak target has been used to choose the chirp parameter of AFDM \cite{ni2026}, but not to design the receive filter.

In the present work, we study the detection of a weak target close to a strong one in AFDM monostatic sensing, with a mismatched filter whose null set is given by the gates of the tracker. AFDM is the case study, but the filter uses only the transmitted block, and it applies to any waveform whose block is known at the receiver, e.g., OFDM. The main results are:
\begin{itemize}
\item the mean leakage of an off-grid strong target depends only on the mean spectrum of the block, so that the transmitter techniques that reshape the data sidelobes do not reduce it, and a null set with half-cell spacing is required;
\item the SNR loss of the filter is set by the sidelobes of the block over the null set: 2.3~dB for the whole region and 0.45~dB for a gate of the tracker;
\item the gated filter detects a target 26~dB weaker than an off-grid strong target, at the centre of a cell, with a probability of 0.88, whereas the MF, receive windows, reciprocal filters and a convolutional neural network do not exceed 0.06; over 16 to 64 coherent blocks it detects targets 7 to 11~dB weaker than the MF with windows, and 8.5~dB weaker than the cancellation for an extended strong target;
\item for an extended strong target, its performance does not depend on the number of scatterers, and the cancellation of one to three components followed by the gated filter is the best receiver;
\item the gate tolerates a prediction error of half a cell and works in a closed loop with an $\alpha$-$\beta$ tracker, and one filter per track keeps the loss of a single track;
\item a projected maximum-likelihood stage reaches the Cram\'er-Rao bound (CRB) when the weak target is more than two cells from the strong one, and the Gram matrix of the filter is obtained from the ambiguity function of the block at one third of the cost.
\end{itemize}

The paper is organized as follows. In Section~\ref{sec:model} we describe the system model, and in Section~\ref{sec:leak} we derive the leakage of an off-grid strong target. The mismatched filter and its SNR loss are reported in Section~\ref{sec:mmf}, and the track-gated null set in Section~\ref{sec:gate}. The numerical results, including the comparison with the cancellation, receive windows and a learned detector, the coherent processing of several blocks and the closed loop with the tracker, are provided in Section~\ref{sec:res}. Finally, conclusions are drawn in Section~\ref{sec:con}.

\section{System model}\label{sec:model}
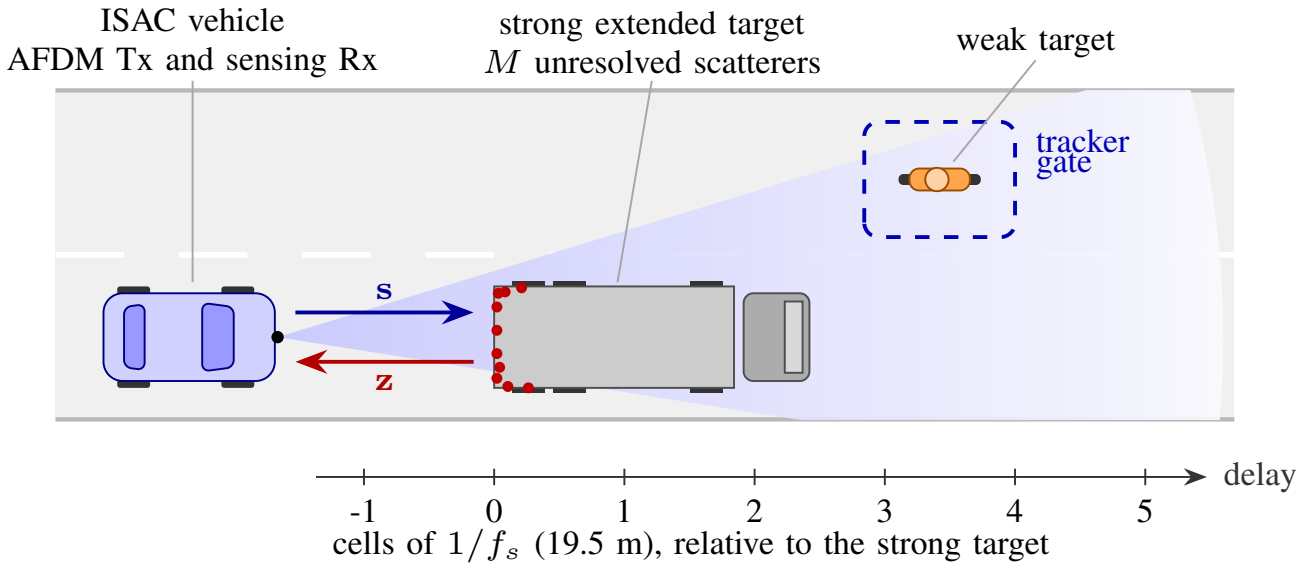
\begin{figure}[t]
\centering
\resizebox{\columnwidth}{!}{
\begin{tikzpicture}[font=\scriptsize, >=Stealth]
\fill[gray!12] (0,-1.2) rectangle (8.6,1.2);
\draw[gray!55, line width=0.9pt] (0,-1.2) -- (8.6,-1.2) (0,1.2) -- (8.6,1.2);
\draw[white, line width=1.2pt, dash pattern=on 5mm off 4mm] (0,0) -- (8.6,0);
\begin{scope}\clip (0,-1.2) rectangle (8.6,1.2);
\shade[left color=blue!22, right color=blue!2, opacity=0.9] (1.62,-0.6) -- ++(-9:6.9) arc (-9:17:6.9) -- cycle;
\end{scope}
\begin{scope}[shift={(0.35,-0.6)}]
  \foreach \x in {0.22,0.98} {\fill[black!80, rounded corners=0.6pt] (\x-0.12,-0.37) rectangle (\x+0.12,-0.31);
                              \fill[black!80, rounded corners=0.6pt] (\x-0.12,0.31) rectangle (\x+0.12,0.37);}
  \draw[blue!50!black, fill=blue!18, rounded corners=4pt] (0,-0.32) rectangle (1.25,0.32);
  \draw[blue!50!black, fill=blue!40, rounded corners=1.5pt] (0.72,-0.25) -- (0.95,-0.22) -- (0.95,0.22) -- (0.72,0.25) -- cycle;
  \draw[blue!50!black, fill=blue!40, rounded corners=1.5pt] (0.15,-0.22) -- (0.3,-0.24) -- (0.3,0.24) -- (0.15,0.22) -- cycle;
  \fill[black] (1.27,0) circle (0.045);
\end{scope}
\begin{scope}[shift={(3.2,-0.6)}]
  \foreach \x in {0.25,0.55,1.55} {\fill[black!80] (\x-0.12,-0.41) rectangle (\x+0.12,-0.36);
                                   \fill[black!80] (\x-0.12,0.36) rectangle (\x+0.12,0.41);}
  \draw[black!70, fill=gray!40] (0,-0.37) rectangle (1.75,0.37);
  \draw[black!70, fill=gray!65, rounded corners=2pt] (1.82,-0.32) rectangle (2.3,0.32);
  \draw[black!70, fill=gray!30] (2.12,-0.26) rectangle (2.25,0.26);
  \foreach \x/\y in {0.02/-0.3,0.02/-0.12,0.02/0.05,0.02/0.22,0.08/0.33,0.1/-0.36,0.2/0.36,0.25/-0.37,0.03/0.32,0.04/-0.22}
    \fill[red!75!black] (\x,\y) circle (0.04);
\end{scope}
\begin{scope}[shift={(6.45,0.55)}]
  \fill[black!80, rounded corners=1pt] (-0.3,-0.04) rectangle (-0.18,0.04);
  \fill[black!80, rounded corners=1pt] (0.18,-0.04) rectangle (0.3,0.04);
  \draw[orange!60!black, fill=orange!70, rounded corners=2pt] (-0.22,-0.08) rectangle (0.22,0.08);
  \draw[orange!60!black, fill=orange!35] (-0.02,0) circle (0.085);
  \draw[blue!70!black, thick, dashed, rounded corners=3pt] (-0.55,-0.42) rectangle (0.55,0.42);
  \node[blue!70!black, anchor=west] at (0.58,0.28) {tracker};
  \node[blue!70!black, anchor=west] at (0.58,0.1) {gate};
\end{scope}
\draw[->, thick, blue!60!black] (1.75,-0.42) -- node[above=-1pt] {$\mathbf s$} (3.05,-0.42);
\draw[->, thick, red!70!black] (3.05,-0.78) -- node[below=-1pt] {$\mathbf z$} (1.75,-0.78);
\node[align=center] at (1.0,1.55) {ISAC vehicle\\AFDM Tx and sensing Rx};
\draw[gray!70] (1.0,1.27) -- (1.0,-0.2);
\node[align=center] at (4.35,1.55) {strong extended target\\$M$ unresolved scatterers};
\draw[gray!70] (4.35,1.27) -- (4.1,-0.2);
\node[align=center] at (7.15,1.55) {weak target};
\draw[gray!70] (7.15,1.42) -- (6.55,0.68);
\draw[->, black!80] (1.9,-1.62) -- (8.4,-1.62) node[right] {delay};
\foreach \i in {-1,0,...,5} {
  \draw[black!80] (3.2+\i*0.95,-1.56) -- (3.2+\i*0.95,-1.68);
  \node[below] at (3.2+\i*0.95,-1.66) {\i};}
\node[anchor=west] at (1.9,-2.12) {cells of $1/f_s$ (19.5~m), relative to the strong target};
\end{tikzpicture}}
\caption{Vehicular ISAC scenario. The ISAC vehicle transmits the AFDM block $\mathbf s$ and receives the echo $\mathbf z$ of a strong extended target with $M$ unresolved scatterers (red dots) and of a weak target a few delay cells away, whose cell is predicted by the tracker (gate).}
\label{fig:scen}
\end{figure}

The scenario is shown in Fig.~\ref{fig:scen}. A vehicle transmits AFDM blocks and receives their echoes with a co-located sensing receiver. Ahead of it, a strong target, for instance a truck, is made of $M$ scatterers that are not resolved, and a weak target, for instance a motorcycle, is a few range cells away. The tracker of the sensing receiver predicts, for every block, the delay-Doppler cell of each tracked target and defines a gate around it.

The AFDM block of $N$ samples is $\mathbf s=\mathbf U\mathbf x$, with $\mathbf U=\boldsymbol\Lambda_{c_1}\mathbf F^{\Hh}\boldsymbol\Lambda_{c_2}$, where $\mathbf F$ is the unitary discrete Fourier transform matrix and $\boldsymbol\Lambda_c=\mathrm{diag}(e^{j2\pi cn^2})$ $(n=0,1,\dots,N-1)$ is a chirp matrix. The vector $\mathbf x$ contains the data symbols and an embedded pilot, surrounded by a guard interval of zeros. A cyclic prefix longer than the largest delay of interest is used, so that delays are cyclic. The echo is
\begin{equation}
\mathbf z=\sum_{m=1}^{M}g_m\mathbf J(\tau_m,\nu_m)\mathbf s+a\,\mathbf J(\tau_w,\nu_w)\mathbf s+\mathbf v,
\label{eq:z}
\end{equation}
where $g_m$, $\tau_m$ and $\nu_m$ are the amplitude, the delay and the Doppler shift of the $m$-th scatterer of the strong target, with $\sum_m|g_m|^2=1$, $a$, $\tau_w$ and $\nu_w$ are those of the weak target, $\mathbf v$ is white Gaussian noise with variance $\sigma^2$ per sample, and $\mathbf J(\tau,\nu)=\mathbf D(\nu)\mathbf T(\tau)$. The matrix $\mathbf T(\tau)=\mathbf F^{\Hh}\mathrm{diag}(e^{-j2\pi f_m\tau})\mathbf F$ applies a delay $\tau$, in samples, and $\mathbf D(\nu)=\mathrm{diag}(e^{j2\pi\nu n})$ a Doppler shift $\nu$, in cycles per sample; both can be fractional. The level of the weak target is $|a|^2$, i.e., its power relative to the strong one, and the sensing SNR is $1/\sigma^2$. The receiver evaluates
\begin{equation}
A(\tau,\nu)=\frac{\left[\mathbf J(\tau,\nu)\mathbf h\right]^{\Hh}\mathbf z}{\mathbf h^{\Hh}\mathbf s}
\label{eq:caf}
\end{equation}
on the grid of delays $l$ and Doppler shifts $k/N$. The MF is $\mathbf h=\mathbf s$.

\section{Off-grid leakage of the strong target}\label{sec:leak}
Let a strong target with unit amplitude be at a delay $\tau_0$ and a Doppler shift $\nu_0=\kappa_0/N$, with $|\tau_0|,|\kappa_0|\le1/2$, i.e., within half a cell of the origin. Its response at the output of the MF, in the cell $(l,k)$, is
\begin{equation}
A_0(l,k)=\frac{\mathbf s^{\Hh}\mathbf J^{\Hh}(l,k/N)\,\mathbf J(\tau_0,\nu_0)\,\mathbf s}{\|\mathbf s\|^2}.
\label{eq:a0}
\end{equation}
The delay is applied in the frequency domain, $\mathbf J(\tau,0)=\mathbf F^{\Hh}\mathrm{diag}(e^{-j2\pi f\tau})\mathbf F$, and the Doppler shift in the time domain, so that, if the data are independent with zero mean and the covariance $\mathrm E[\mathbf s\mathbf s^{\Hh}]$ is circulant, i.e., the block has a constant mean power and a mean spectrum $P_m=\mathrm E|S_m|^2$ $(m=0,1,\dots,N-1)$, after simple algebra the mean of (\ref{eq:a0}) is
\begin{equation}
\mathrm E[A_0(l,k)]=e^{j\phi}\,R_P(l-\tau_0)\,D_N(k-\kappa_0),
\label{eq:rp}
\end{equation}
where $R_P(x)=\sum_m P_m e^{-j2\pi f_m x}/\sum_m P_m$ is the normalized autocorrelation of the block, $f_m$ is the normalized frequency of the $m$-th bin, $D_N(x)=\sin(\pi x)/(N\sin(\pi x/N))$ is the Dirichlet kernel, and $\phi$ is a phase that does not depend on the block. For a flat mean spectrum, $|R_P(x)|=|D_N(x)|$ and
\begin{equation}
|\mathrm E[A_0(l,k)]|=|D_N(l-\tau_0)\,D_N(k-\kappa_0)|.
\label{eq:dir}
\end{equation}
The data add a term with zero mean, the data sidelobes, whose power in each cell is of the order of $1/N$.

Equation (\ref{eq:rp}) is the delay-Doppler form of two known results: the mean ambiguity function of a random waveform is that of its mean autocorrelation \cite{liu2025iceberg}, and a target between two cells leaks into the neighbouring cells, as in the straddle loss of radar \cite{richards2014}. Two remarks follow from (\ref{eq:dir}). First, the mean response depends only on the second-order statistics of the block, and not on the modulation matrix $\mathbf U$: it is the same for AFDM and for any other waveform with a flat spectrum, and it is not changed by a phase mask or a perturbation of the data, that only act on the zero-mean term. This explains why the transmitter techniques that reshape the data sidelobes \cite{du2024pcs,cui2026c2,cui2026plim,meng2026} are not effective when the strong target is off the grid; the leakage in delay can be reduced at the transmitter only by shaping the mean spectrum $P_m$, i.e., by a spectral taper, at the cost of resolution and SNR. Second, the leakage decays as $1/(\pi x)$ with the distance $x$ from the target, i.e., slowly. For an offset of half a cell in both dimensions, the response is $-7.8$~dB in the adjacent cells, $-17.4$~dB at two cells and $-24.7$~dB at four cells in delay, whereas the data sidelobes are at $-28.4$~dB per cell for 16-QAM with $N=512$. In the region of delays $1$--$10$ and Doppler shifts from $-5$ to $5$ bins, the leakage is higher than the data sidelobes in 20 cells out of 110; a target $26$~dB weaker than the strong one is hidden in most of them.

The mismatched filter designed on the cells of the grid nulls $\mathbf J^{\Hh}(l,k/N)\mathbf s$, but the echo $\mathbf J(\tau_0,\nu_0)\mathbf s$ of an off-grid target is not in the span of these vectors, so that the residual is of the order of (\ref{eq:dir}). A null set with half-cell spacing approximates the continuous set of responses $\{\mathbf J(\tau,\nu)\mathbf s\}$ around each point; in numerical results we show that this spacing is sufficient.

\section{Mismatched filter}\label{sec:mmf}
For a set $\mathcal C$ of delay-Doppler points and $\mathbf B=[\mathbf J^{\Hh}(\tau,\nu)\mathbf s]_{(\tau,\nu)\in\mathcal C}$, the filter that minimizes the response of the strong target in $\mathcal C$ plus $\delta\|\mathbf h\|^2$, with $\mathbf h^{\Hh}\mathbf s=\|\mathbf s\|^2$, is proportional to
\begin{equation}
\mathbf h=\mathbf s-\mathbf B(\delta\mathbf I+\mathbf B^{\Hh}\mathbf B)^{-1}\mathbf B^{\Hh}\mathbf s ,
\label{eq:h}
\end{equation}
where $\delta$ is the ratio between the noise power and the power of the strong target.

\begin{lemma}\label{pr:loss}
For $\delta\to0$, the SNR loss $L=\|\mathbf h\|^2\|\mathbf s\|^2/|\mathbf h^{\Hh}\mathbf s|^2$ is $L=1/(1-\rho)$, where $\rho=\|\mathbf P_{\mathbf B}\mathbf s\|^2/\|\mathbf s\|^2$ is the fraction of the energy of the block in the span of $\mathbf B$. If the columns of $\mathbf B$ are almost orthogonal, $\rho\approx\mathrm{ISL}_{\mathcal C}=\sum_{\mathcal C}|\chi(\tau,\nu)|^2/\|\mathbf s\|^4$.
\end{lemma}
\begin{IEEEproof}
For $\delta\to0$, $\mathbf h=\mathbf P^\perp\mathbf s$, so that $\mathbf h^{\Hh}\mathbf s=\|\mathbf h\|^2=\|\mathbf P^\perp\mathbf s\|^2=(1-\rho)\|\mathbf s\|^2$. Since $\mathbf J$ is unitary, every column has norm $\|\mathbf s\|$; if they are orthogonal, $\mathbf P_{\mathbf B}=\mathbf B\mathbf B^{\Hh}/\|\mathbf s\|^2$, and $\|\mathbf P_{\mathbf B}\mathbf s\|^2=\|\mathbf B^{\Hh}\mathbf s\|^2/\|\mathbf s\|^2$, whose elements are the values of the AF.
\end{IEEEproof}
For $\delta>0$, using the singular value decomposition $\mathbf B=\boldsymbol\Psi\boldsymbol\Sigma\mathbf V^{\Hh}$, (\ref{eq:h}) becomes $\mathbf h=\mathbf s-\boldsymbol\Psi\,\mathrm{diag}(r_i)\,\boldsymbol\Psi^{\Hh}\mathbf s$, with $r_i=\sigma_i^2/(\delta+\sigma_i^2)$, and the loss is
\begin{equation}
L=\frac{1-\sum_i\beta_i r_i(2-r_i)}{\left(1-\sum_i\beta_i r_i\right)^2},
\label{eq:lreg}
\end{equation}
where $\sigma_i$ and $\boldsymbol\psi_i$ are the singular values and the left singular vectors of $\mathbf B$, and $\beta_i=|\boldsymbol\psi_i^{\Hh}\mathbf s|^2/\|\mathbf s\|^2$ is the fraction of the energy of the block along $\boldsymbol\psi_i$. For $\delta\to0$, $r_i=1$ in the span of $\mathbf B$ and (\ref{eq:lreg}) reduces to $1/(1-\rho)$. From an inspection of (\ref{eq:lreg}), it is evident that the directions with $\sigma_i^2\ll\delta$ do not contribute to the loss, i.e., $\delta$ sets the effective rank of the null set. Therefore, for a dense null set, whose columns are strongly correlated, $\rho$ is close to one, but the loss is limited by the regularization, that also limits the depth of the nulls to the level of the noise. Moreover, the loss depends on how the energy of the block is spread over the singular directions of $\mathbf B$, i.e., on the arrangement of the null points more than on their number: the points of one gate are correlated and share a few directions, whereas points spread over the region add independent directions. Therefore, a null set should be compact, and a separate filter should be used for each gate.

The computation of (\ref{eq:h}) requires the $|\mathcal C|$ columns of $\mathbf B$, i.e., $|\mathcal C|$ inverse FFTs of the spectrum of $\mathbf s$ with a phase ramp, the Gram matrix $\mathbf B^{\Hh}\mathbf B$ ($|\mathcal C|^2N/2$ complex multiply-accumulates, CMAC), a Cholesky factorization ($|\mathcal C|^3/6$) and two products of size $N|\mathcal C|$. It depends only on the transmitted block and on the gates, and not on the echo, so that its computation can start as soon as the block is generated. The Gram matrix can also be obtained from samples of the AF of the block. With $\mathbf J(\tau,\nu)=\mathbf D(\nu)\mathbf T(\tau)$, where $\mathbf D$ is the Doppler shift and $\mathbf T$ the delay, $(\mathbf B^{\Hh}\mathbf B)_{ij}=\mathbf s^{\Hh}\mathbf D(\nu_i)\mathbf T(\tau_i-\tau_j)\mathbf D(-\nu_j)\mathbf s$, and, since $\mathbf D(\nu)\mathbf T(\tau)\mathbf D(-\nu)=e^{j2\pi\nu\tau}\mathbf T(\tau)$ when $N\nu$ is an integer and the delay is cyclic,
\begin{equation}
(\mathbf B^{\Hh}\mathbf B)_{ij}=e^{j2\pi\nu_i(\tau_i-\tau_j)}\,\chi(\tau_j-\tau_i,\nu_j-\nu_i),
\label{eq:gaf}
\end{equation}
with $\chi(\tau,\nu)=\mathbf s^{\Hh}\mathbf T(-\tau)\mathbf D(-\nu)\mathbf s$. For half-cell delays (\ref{eq:gaf}) is approximate, because the phase ramp of a fractional delay wraps at the Nyquist frequency and a Doppler shift of $k$ bins changes it in $k$ edge bins; with a guard band at the edges of the band, these bins carry no energy and (\ref{eq:gaf}) is exact for integer Doppler shifts. The AF is needed only on the distinct differences of $\mathcal C$, 169 for the 49 points of a full gate, which can be computed with one inverse FFT and one FFT of length $2N$ per delay difference (13), i.e., about 0.2~MCMAC instead of 0.6~MCMAC for the products. 

\section{Track-gated null set}\label{sec:gate}
\begin{figure*}[t]
\centering
\begin{tikzpicture}[font=\footnotesize, >={Latex[length=1.6mm]}, line width=0.5pt, y=0.8cm,
  box/.style={draw, align=center, minimum height=8.5mm, minimum width=23mm, inner sep=2pt, fill=white},
  pre/.style={box, fill=black!8},
  opt/.style={box, dashed},
  dot/.style={circle, fill, inner sep=0.9pt}]
\node[box] (trk) at (0,2.4) {Tracker\\predicted cells $(\hat l,\hat k)$};
\node[pre] (C)   at (3.3,2.4) {Null set $\mathcal C$\\(\ref{eq:cg})};
\node[pre] (h)   at (6.6,2.4) {Gated MMF $\mathbf h$\\(\ref{eq:h}), Gram from (\ref{eq:gaf})};
\node[pre] (hs)  at (6.6,-2.4) {Search MMF\\209 half-cell nulls};
\node[opt] (canc) at (3.3,0.8) {Cancellation of\\1--3 components};
\node[box] (cg)  at (6.6,0.8) {CAF (\ref{eq:caf})\\in the gates};
\node[box] (tg)  at (9.7,0.8) {Gate test};
\node[box] (cs)  at (6.6,-0.8) {CAF (\ref{eq:caf})\\in the region};
\node[box] (ts)  at (9.7,-0.8) {Search test};
\node[draw, circle, inner sep=1.2pt, font=\scriptsize] (or) at (11.75,0) {OR};
\node[box] (pml) at (14.0,0) {Projected ML (\ref{eq:pml})\\delay and Doppler};
\coordinate (zin) at (-0.9,0);
\node[dot] (sp) at (1.0,0) {};
\draw (zin) node[left] {echo $\mathbf z$} -- (sp);
\draw[->] (sp) |- (canc.west);
\draw[->] (sp) |- (cs.west);
\draw[<-] (h.east) -- ++(1.4,0) node[right] {$\mathbf s$};
\draw[<-] (hs.east) -- ++(1.4,0) node[right] {$\mathbf s$};
\draw[->] (trk) -- (C);
\draw[->] (C) -- (h);
\draw[->] (h) -- (cg);
\draw[->] (hs) -- (cs);
\draw[->] (canc) -- (cg);
\draw[->] (cg) -- (tg);
\draw[->] (cs) -- (ts);
\draw[->] (tg.east) -| (or.north);
\draw[->] (ts.east) -| (or.south);
\draw[->] (or) -- (pml);
\draw[->] (pml.north) |- node[pos=0.75, above, font=\scriptsize] {delay and Doppler estimates $\hat\tau,\hat\nu$} (0,3.4) -- (trk.north);
\end{tikzpicture}
\caption{Block diagram of the sensing receiver. The null set and the filters (shaded) depend only on the transmitted block $\mathbf s$ and on the predictions of the tracker, and not on the echo, so that they are computed while $\mathbf s$ is transmitted. On the echo, the gated filter is evaluated in the gates and the search filter in the whole region; a target is detected if either test is passed, and its delay and Doppler shift are estimated by the projected likelihood in the gate. The cancellation of one to three components (dashed) is used for extended strong targets.}
\label{fig:rx}
\end{figure*}
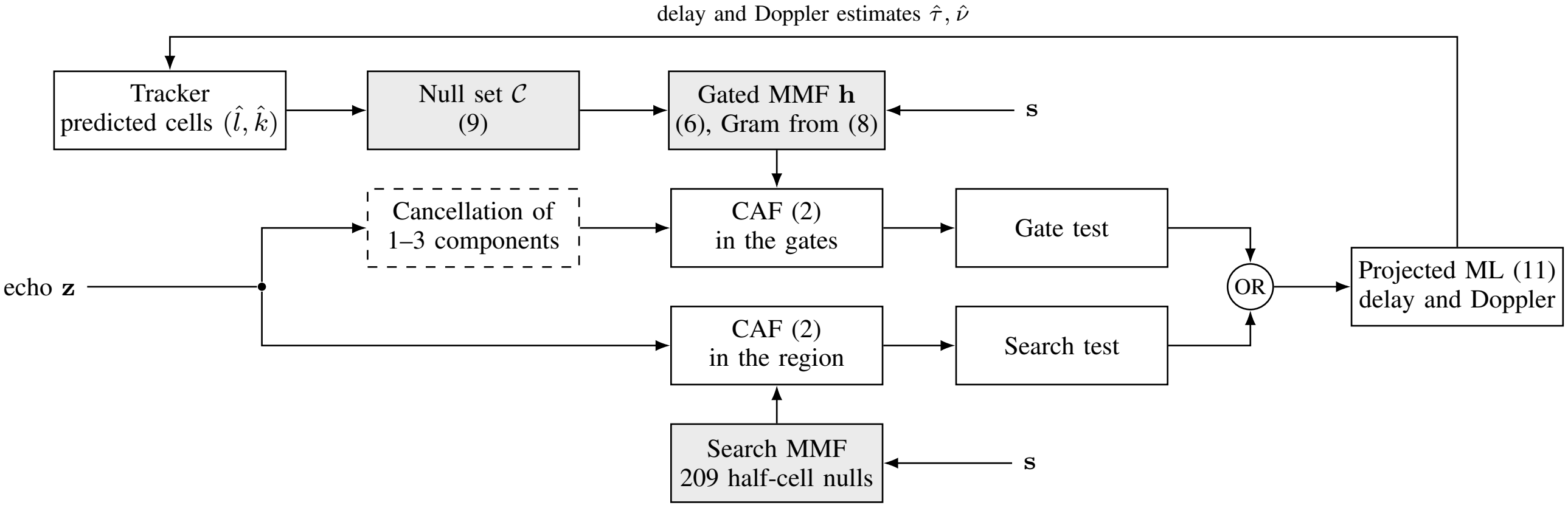

The delay-Doppler map of the proposed receiver is shown in Fig.~\ref{fig:dd}, and its block diagram in Fig.~\ref{fig:rx}. The tracker predicts, for each tracked weak target, the delay-Doppler cell $(\hat l,\hat k)$ of the next block, and defines a gate $\mathcal G$ of $(2g+1)\times(2g+1)$ cells around it. The null set of the gated filter is the set of half-cell points within half a cell of the gate cells,
\begin{multline}
\mathcal C(\mathcal G,\mathbf d)=\{(l+\Delta_l-d_l,\;k+\Delta_k-d_k):\\
(l,k)\in\mathcal G,\ \Delta_l,\Delta_k\in\{-\tfrac12,0,\tfrac12\}\},
\label{eq:cg}
\end{multline}
for a strong target in the cell $\mathbf d=(d_l,d_k)$, since the response at the cell $c$ of a target at $\mathbf d$ is, up to a phase, the response at $c-\mathbf d$ of a target at the origin. The points within one cell of the strong target are excluded, because nulling its main lobe would cost the whole SNR. For $g=1$ and a gate inside the region, $|\mathcal C|=49$. When the tracker also follows several strong targets, the null set is the union of (\ref{eq:cg}) over their predicted cells.

On the same echo, a search filter with the robust null set of the whole region (209 half-cell points) detects new targets and the tracked targets that fall outside their gate. Each filter has its own threshold, set for a false alarm probability of $10^{-2}$ on the maximum over its cells (the gate or the region), and a tracked target is detected if either test is passed, so that the false alarm probability of the combination is at most $2\times10^{-2}$. With $Q$ tracks, one filter can null the union of the gates, or one filter per gate can null only its own gate. Since the loss grows with $|\mathcal C|$ (Lemma~\ref{pr:loss}), and the cost of (\ref{eq:h}) with $|\mathcal C|^2$, $Q$ filters with $|\mathcal C|$ nulls have a lower loss and a lower cost than one filter with $Q|\mathcal C|$ nulls; the price is $Q$ evaluations of (\ref{eq:caf}) instead of one, each on 9 cells.

\begin{figure}[t]
\centering
\begin{tikzpicture}[font=\footnotesize, x=0.6cm, y=0.6cm,
  gatec/.style={blue!65!black}]
\colorlet{lk}{red!75!black}
\fill[lk!8!white] (-1.5,-3.5) rectangle (-0.5,-2.5);
\fill[lk!16!white] (-1.5,-2.5) rectangle (-0.5,-1.5);
\fill[lk!28!white] (-1.5,-1.5) rectangle (-0.5,-0.5);
\fill[lk!63!white] (-1.5,-0.5) rectangle (-0.5,0.5);
\fill[lk!39!white] (-1.5,0.5) rectangle (-0.5,1.5);
\fill[lk!21!white] (-1.5,1.5) rectangle (-0.5,2.5);
\fill[lk!11!white] (-1.5,2.5) rectangle (-0.5,3.5);
\fill[lk!37!white] (-0.5,-3.5) rectangle (0.5,-2.5);
\fill[lk!45!white] (-0.5,-2.5) rectangle (0.5,-1.5);
\fill[lk!58!white] (-0.5,-1.5) rectangle (0.5,-0.5);
\fill[lk!93!white] (-0.5,-0.5) rectangle (0.5,0.5);
\fill[lk!69!white] (-0.5,0.5) rectangle (0.5,1.5);
\fill[lk!50!white] (-0.5,1.5) rectangle (0.5,2.5);
\fill[lk!41!white] (-0.5,2.5) rectangle (0.5,3.5);
\fill[lk!24!white] (0.5,-3.5) rectangle (1.5,-2.5);
\fill[lk!31!white] (0.5,-2.5) rectangle (1.5,-1.5);
\fill[lk!44!white] (0.5,-1.5) rectangle (1.5,-0.5);
\fill[lk!79!white] (0.5,-0.5) rectangle (1.5,0.5);
\fill[lk!55!white] (0.5,0.5) rectangle (1.5,1.5);
\fill[lk!37!white] (0.5,1.5) rectangle (1.5,2.5);
\fill[lk!27!white] (0.5,2.5) rectangle (1.5,3.5);
\fill[lk!3!white] (1.5,-3.5) rectangle (2.5,-2.5);
\fill[lk!11!white] (1.5,-2.5) rectangle (2.5,-1.5);
\fill[lk!24!white] (1.5,-1.5) rectangle (2.5,-0.5);
\fill[lk!59!white] (1.5,-0.5) rectangle (2.5,0.5);
\fill[lk!35!white] (1.5,0.5) rectangle (2.5,1.5);
\fill[lk!17!white] (1.5,1.5) rectangle (2.5,2.5);
\fill[lk!7!white] (1.5,2.5) rectangle (2.5,3.5);
\fill[lk!0!white] (2.5,-3.5) rectangle (3.5,-2.5);
\fill[lk!1!white] (2.5,-2.5) rectangle (3.5,-1.5);
\fill[lk!14!white] (2.5,-1.5) rectangle (3.5,-0.5);
\fill[lk!49!white] (2.5,-0.5) rectangle (3.5,0.5);
\fill[lk!25!white] (2.5,0.5) rectangle (3.5,1.5);
\fill[lk!6!white] (2.5,1.5) rectangle (3.5,2.5);
\fill[lk!0!white] (2.5,2.5) rectangle (3.5,3.5);
\fill[lk!0!white] (3.5,-3.5) rectangle (4.5,-2.5);
\fill[lk!0!white] (3.5,-2.5) rectangle (4.5,-1.5);
\fill[lk!7!white] (3.5,-1.5) rectangle (4.5,-0.5);
\fill[lk!42!white] (3.5,-0.5) rectangle (4.5,0.5);
\fill[lk!18!white] (3.5,0.5) rectangle (4.5,1.5);
\fill[lk!0!white] (3.5,1.5) rectangle (4.5,2.5);
\fill[lk!0!white] (3.5,2.5) rectangle (4.5,3.5);
\fill[lk!0!white] (4.5,-3.5) rectangle (5.5,-2.5);
\fill[lk!0!white] (4.5,-2.5) rectangle (5.5,-1.5);
\fill[lk!2!white] (4.5,-1.5) rectangle (5.5,-0.5);
\fill[lk!36!white] (4.5,-0.5) rectangle (5.5,0.5);
\fill[lk!13!white] (4.5,0.5) rectangle (5.5,1.5);
\fill[lk!0!white] (4.5,1.5) rectangle (5.5,2.5);
\fill[lk!0!white] (4.5,2.5) rectangle (5.5,3.5);
\fill[lk!0!white] (5.5,-3.5) rectangle (6.5,-2.5);
\fill[lk!0!white] (5.5,-2.5) rectangle (6.5,-1.5);
\fill[lk!0!white] (5.5,-1.5) rectangle (6.5,-0.5);
\fill[lk!32!white] (5.5,-0.5) rectangle (6.5,0.5);
\fill[lk!8!white] (5.5,0.5) rectangle (6.5,1.5);
\fill[lk!0!white] (5.5,1.5) rectangle (6.5,2.5);
\fill[lk!0!white] (5.5,2.5) rectangle (6.5,3.5);
\fill[lk!0!white] (6.5,-3.5) rectangle (7.5,-2.5);
\fill[lk!0!white] (6.5,-2.5) rectangle (7.5,-1.5);
\fill[lk!0!white] (6.5,-1.5) rectangle (7.5,-0.5);
\fill[lk!29!white] (6.5,-0.5) rectangle (7.5,0.5);
\fill[lk!5!white] (6.5,0.5) rectangle (7.5,1.5);
\fill[lk!0!white] (6.5,1.5) rectangle (7.5,2.5);
\fill[lk!0!white] (6.5,2.5) rectangle (7.5,3.5);
\foreach \x in {-0.5,0.5,...,6.5} \draw[white, line width=0.3pt] (\x,-3.5) -- (\x,3.5);
\foreach \y in {-2.5,-1.5,...,2.5} \draw[white, line width=0.3pt] (-1.5,\y) -- (7.5,\y);
\draw[black!80, thin] (-1.5,-3.5) rectangle (7.5,3.5);
\foreach \l in {-1,0,...,7} {\draw[black!80] (\l,-3.5) -- (\l,-3.65); \node[below=1pt] at (\l,-3.5) {\scriptsize $\l$};}
\foreach \k in {-3,...,3} {\draw[black!80] (-1.5,\k) -- (-1.65,\k); \node[left=1pt] at (-1.5,\k) {\scriptsize $\k$};}
\node at (3,-4.5) {Delay bin $l$};
\node[rotate=90] at (-2.75,0) {Doppler bin $k$};
\draw[black, dashed, thick] (1.5,-2.5) rectangle (7.5,2.5);
\draw[gatec, thick] (3.5,-0.5) rectangle (6.5,2.5);
\foreach \x in {3.5,4,...,6.5} \foreach \y in {-0.5,0,...,2.5} \fill[gatec] (\x,\y) circle (1.1pt);
\draw[black, line width=0.9pt] (5,1) ++(-3.2pt,-3.2pt) -- ++(6.4pt,6.4pt) ++(-6.4pt,0) -- ++(6.4pt,-6.4pt);
\node[regular polygon, regular polygon sides=3, fill=orange!90!black, draw=black, line width=0.4pt, inner sep=1.5pt] at (4.1,1.15) {};
\node[star, star points=5, star point ratio=2.3, fill=white, draw=black, line width=0.5pt, inner sep=1.5pt] at (0.35,0.25) {};
\begin{scope}[shift={(8.3,-3.5)}]
\foreach \i in {0,...,39} {\pgfmathsetmacro{\g}{2.5*(\i+1)}\fill[lk!\g!white] (0,{\i*0.175}) rectangle (0.45,{(\i+1)*0.175});}
\draw[black!80, thin] (0,0) rectangle (0.45,7);
\foreach \v/\y in {0/7,-10/5.25,-20/3.5,-30/1.75,-40/0} {\draw[black!80] (0.45,\y) -- (0.6,\y); \node[right=0pt] at (0.55,\y) {\scriptsize $\v$};}
\node[rotate=90] at (2.05,3.5) {Mean leakage (dB)};
\end{scope}
\begin{scope}[shift={(-2.0,-5.35)}, every node/.style={font=\scriptsize}]
\node[star, star points=5, star point ratio=2.3, fill=white, draw=black, line width=0.5pt, inner sep=1.3pt] at (0,0) {};
\node[right] at (0.2,0) {strong target};
\node[regular polygon, regular polygon sides=3, fill=orange!90!black, draw=black, line width=0.4pt, inner sep=1.3pt] at (4.3,0) {};
\node[right] at (4.5,0) {weak target};
\draw[black, line width=0.9pt] (8.3,0) ++(-2.8pt,-2.8pt) -- ++(5.6pt,5.6pt) ++(-5.6pt,0) -- ++(5.6pt,-5.6pt);
\node[right] at (8.5,0) {predicted cell $(\hat l,\hat k)$};
\draw[gatec, thick] (-0.25,-0.95) rectangle (0.25,-0.55);
\node[right] at (0.2,-0.75) {gate $\mathcal G$};
\fill[gatec] (4.3,-0.75) circle (1.1pt);
\node[right] at (4.5,-0.75) {null points $\mathcal C$};
\draw[black, dashed, thick] (8.05,-0.95) rectangle (8.55,-0.55);
\node[right] at (8.5,-0.75) {search region};
\end{scope}
\end{tikzpicture}
\caption{Delay-Doppler map. The colour gives the mean leakage (\ref{eq:dir}) of a strong target at $(0.35,0.25)$. The tracker predicts the cell $(\hat l,\hat k)$ of the weak target; the gate $\mathcal G$ is the $3\times3$ block of cells around it, and the null points $\mathcal C$ are spaced by half a cell within half a cell of the gate. The search filter covers the whole search region.}
\label{fig:dd}
\end{figure}
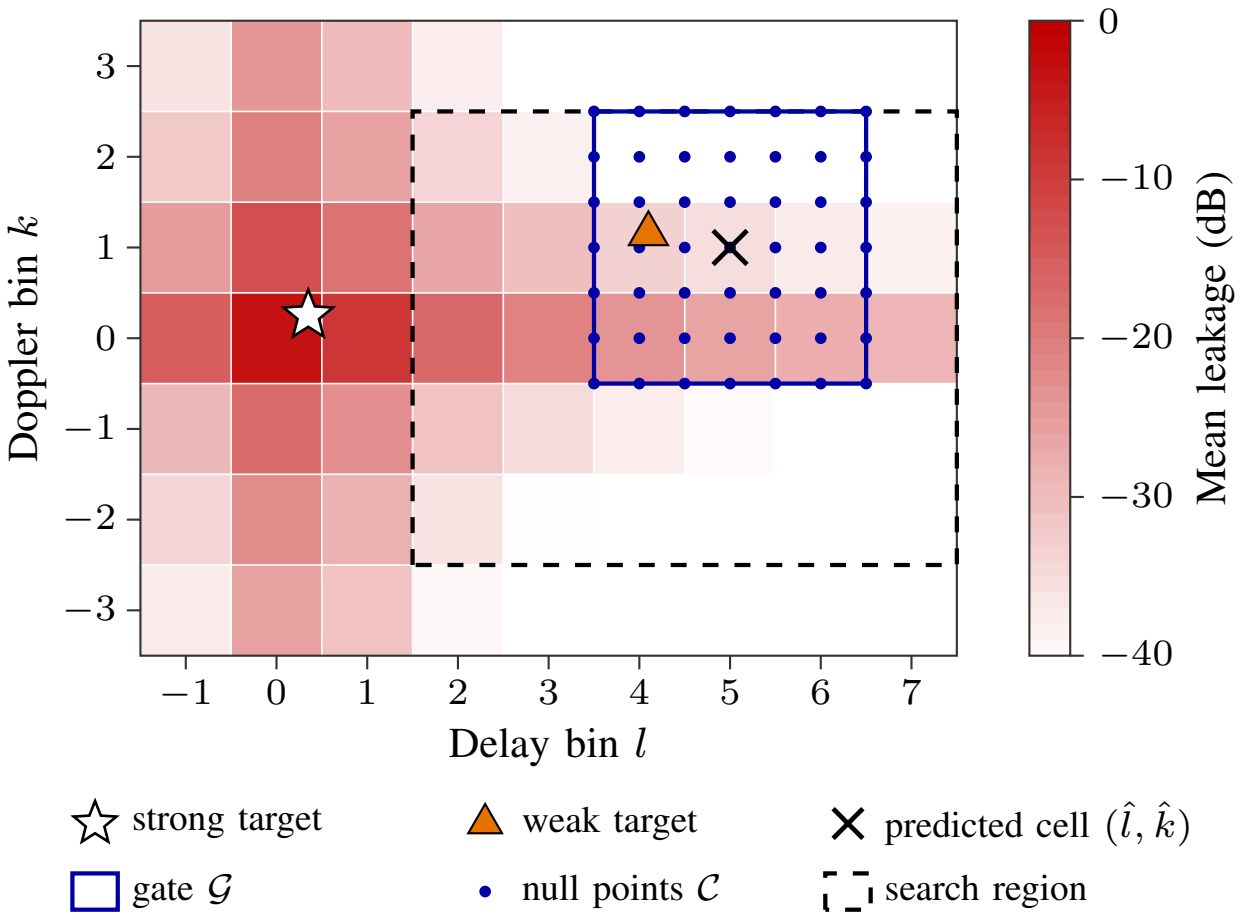

\section{Numerical results}\label{sec:res}
Unless stated otherwise, the parameters are the following. The block has $N=512$ samples and a cyclic prefix of 36 samples, the carrier frequency is 28~GHz and the sampling frequency $f_s=7.68$~MHz, so that a delay cell is 130~ns (19.5~m in range) and a Doppler bin is 15~kHz. The chirp parameters are $c_1=5/(2N)$, that gives full diversity for a maximum normalized Doppler of one bin, and $c_2=0.25/(2N)$. The block carries 400 16-QAM symbols and an embedded pilot in the central chirp, with a guard interval of 55 chirps on each side, that has 22\% of the energy of the block. The strong target has a sensing SNR of 10~dB, i.e., $\sigma^2=0.1$, and $\delta=\sigma^2$; it is within half a cell of the origin, either as a point target with an offset uniform in $(-0.5,0.5)$ cell in delay and Doppler (off the grid) or with zero offset (on the grid), or as the extended target . The weak target has a random phase and is at the centre of a cell with delay from 2 to 10 and Doppler shift from $-2$ to 2 bins; a weak target off the grid has a straddle loss of up to 3.9~dB, and it costs about 2~dB in the closed loop. The tracker predicts its cell with an error uniform in $\{-1,0,1\}$ in each dimension, and the gate is the $3\times3$ block of cells around the prediction, cut at the border of the region, so that the gate always contains the target and has 38 null points on average. The threshold is set for a false alarm probability of $10^{-2}$ on the maximum of $|A|^2$ in the gate without the weak target, and the detection probability is the probability that $|A|^2$ in the cell of the weak target exceeds it. The results are given in delay cells and Doppler bins. A Doppler bin of one block is 15~kHz, i.e., 80~m/s at 28~GHz, so that the radial velocities of road users are resolved only over several blocks. At 400~MHz with $N=512$, which has not been simulated, a delay cell is 0.375~m, but a block lasts 1.37~$\mu$s, so that the filter costs about 420~GCMAC/s per track, a CPI of 64 blocks resolves only 60~m/s, and a vehicle spans several cells, i.e., it is a wide target. The gated filter has 49 null points for a gate inside the region and 47 in the larger region. The 95\% confidence intervals are estimated by bootstrap over the blocks, with the threshold estimated again in each resample; with $2\times10^4$ blocks, it is $\pm0.012$ for a detection probability of 0.86.

\subsection{Leakage, null spacing and SNR loss}\label{sec:val}
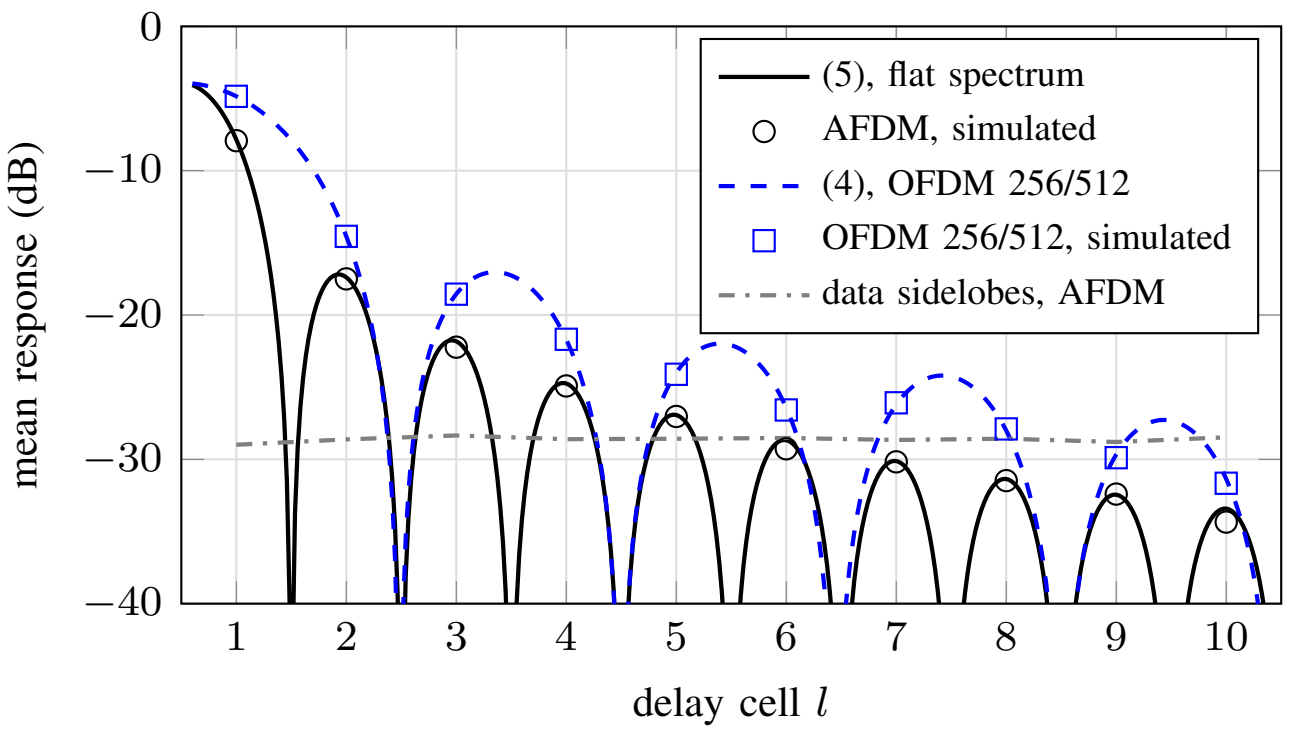
\begin{figure}[t]
\centering
\begin{tikzpicture}
\begin{axis}[width=\columnwidth, height=5.4cm, xmin=0.5, xmax=10.5, ymin=-40, ymax=0, xtick={1,...,10},
  xlabel={delay cell $l$}, ylabel={mean response (dB)}, grid=major, grid style={gray!25},
  legend style={font=\scriptsize, at={(0.98,0.98)}, anchor=north east, cells={anchor=west}}, tick label style={font=\footnotesize}, label style={font=\footnotesize}]
\addplot[black, thick] table[x=x, y=flat] {figs/fig_leakc.dat};
\addlegendentry{(\ref{eq:dir}), flat spectrum}
\addplot[only marks, mark=o, black] table[x=l, y=afdm] {figs/fig_leak.dat};
\addlegendentry{AFDM, simulated}
\addplot[blue, thick, dashed] table[x=x, y=ofdm256] {figs/fig_leakc.dat};
\addlegendentry{(\ref{eq:rp}), OFDM 256/512}
\addplot[only marks, mark=square, blue] table[x=l, y=ofdm256] {figs/fig_leak.dat};
\addlegendentry{OFDM 256/512, simulated}
\addplot[gray, thick, dashdotted] table[x=l, y=afdm_side] {figs/fig_leak.dat};
\addlegendentry{data sidelobes, AFDM}
\end{axis}
\end{tikzpicture}
\caption{Mean response of a strong target with $\tau_0=\kappa_0=0.5$ at zero Doppler versus the delay cell: law (\ref{eq:dir}) for a flat spectrum and (\ref{eq:rp}) for OFDM with 256 of 512 active subcarriers (lines), simulation on 1000 blocks (markers), and power of the data sidelobes per cell of a 16-QAM AFDM block with $N=512$.}
\label{fig:leak}
\end{figure}

The leakage law (\ref{eq:rp}) is compared with the simulation in Fig.~\ref{fig:leak}, at zero Doppler, for $\tau_0=\kappa_0=0.5$ (1000 blocks); over the whole region it has been verified on 2000 blocks. For OFDM the deviation is less than 0.4~dB in all the cells where the leakage is above $-30$~dB, also with 256 of 512 active subcarriers. For AFDM the mean deviation is 0.35~dB and the largest 2.0~dB, because the deterministic pilot and its guard interval make the covariance not exactly circulant; at zero Doppler the deviation is at most 0.3~dB.

To choose the spacing of the null set, we evaluated, on 200 blocks without noise, the mean residual of an off-grid point strong target in a $3\times3$ gate after the filter (\ref{eq:h}), with the null points within half a cell of the gate cells. With the gate cells only (spacing of one cell, 6.7 nulls), the residual is $-30.2$~dB, i.e., of the order of (\ref{eq:dir}). With a spacing of 1/2, 1/3 and 1/4 cell (38, 77 and 129 nulls), the residual is $-49.9$, $-50.6$ and $-50.8$~dB, and the loss 0.44, 0.58 and 0.63~dB, respectively. We observe that the half-cell residual is 13~dB below the noise per cell at a sensing SNR of 10~dB ($-37.1$~dB). Therefore, a spacing of half a cell is sufficient, and a finer spacing increases the loss without reducing the residual.

\begin{figure}[t]
\centering
\begin{tikzpicture}
\begin{axis}[width=\columnwidth, height=5.2cm, xmin=0, xmax=220, ymin=0, ymax=2.5,
  xlabel={number of null points $|\mathcal C|$}, ylabel={SNR loss (dB)}, grid=major, grid style={gray!25},
  legend style={font=\scriptsize, at={(0.01,0.99)}, anchor=north west, cells={anchor=west}, inner sep=1pt, row sep=-2pt, fill=white, fill opacity=0.85, text opacity=1}, legend image post style={scale=0.7}, tick label style={font=\footnotesize}, label style={font=\footnotesize}]
\addplot[blue, thick, mark=o] coordinates {(6.7,0.04) (38.0,0.44) (76.6,0.58) (128.5,0.63)};
\addlegendentry{one $3\times3$ gate, spacing 1 to 1/4}
\addplot[red!70!black, thick, mark=square] coordinates {(47.4,0.52) (86.6,0.96) (146.7,1.56) (189.2,1.93)};
\addlegendentry{joint filter, $Q=1$ to 6 gates}
\addplot[only marks, mark=triangle*, mark size=3pt, black] coordinates {(50,0.289)};
\addlegendentry{whole region, grid cells}
\addplot[only marks, mark=diamond*, mark size=3pt, black] coordinates {(209,2.307)};
\addlegendentry{whole region, half-cell}
\end{axis}
\end{tikzpicture}
\caption{SNR loss of the mismatched filter versus the number of null points: one $3\times3$ gate with a spacing of 1, 1/2, 1/3 and 1/4 cell; joint filter of $Q=1$, 2, 4 and 6 gates with half-cell spacing; the 50 cells and the 209 half-cell points of the whole region ($\delta=\sigma^2$, sensing SNR 10~dB).}
\label{fig:loss}
\end{figure}
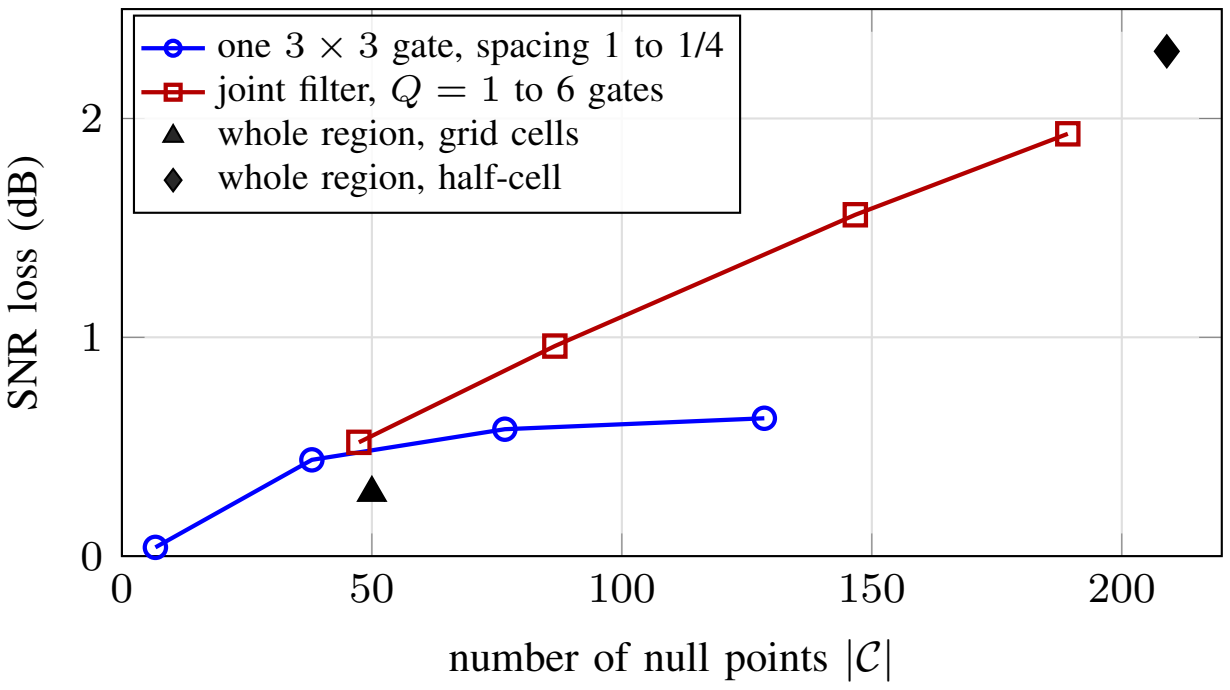

The loss law (\ref{eq:lreg}) is verified as follows. For the 50 cells of the grid the columns are almost orthogonal and $r_i\approx1$: (\ref{eq:lreg}) and the simulation give 0.29~dB, and the ISL approximation 0.31~dB (100 blocks). For the 209 half-cell points the columns are strongly correlated: the block has 99.8\% of its energy in the span of $\mathbf B$, so that $1/(1-\rho)$ would give 26.3~dB, but the sum of the $r_i$ is 115.5, and (\ref{eq:lreg}) gives 2.31~dB, equal to the simulation, whereas the ISL approximation gives 2.68~dB. The loss is reported in Fig.~\ref{fig:loss} versus the number of null points, for different null sets. We observe that the loss depends on the arrangement of the points more than on their number. Within one gate the points are correlated, and the loss saturates at 0.63~dB with 129 points, whereas the joint filter of $Q$ gates, that spreads the points over the region, has a loss that grows almost linearly, to 1.93~dB with 189 points; the 209 half-cell points of the whole region have a loss of 2.31~dB. This confirms that a null set should be compact. A block with lower sidelobes has a lower loss (0.17~dB on the grid for a waveform with 2.9~dB lower ISL), so that transmitter and receiver techniques are complementary.

With these null sets, we first consider the detection with a point strong target, on $2\times10^4$ blocks. With the strong target off the grid, the MF detects a target 26~dB weaker with a probability of 0.00, the robust filter, that nulls the 209 half-cell points of the whole region, i.e., a delay-Doppler version of the region-of-interest filter of \cite{yang2026roimmf}, 0.63, at a loss of 2.31~dB, and the gated filter, with 38 points on average, 0.88 (95\% interval 0.87--0.89), at a loss of 0.45~dB; on the grid, the three receivers reach 0.05, 0.66 and 0.90, respectively. The independent run of Table~\ref{tab:ext} gives 0.86 (0.85--0.87), i.e., about two standard deviations of the difference of two runs.

The regularization $\delta$ is set to the ratio between the noise power and the power of the strong target, that the tracker estimates. The filter is robust to an error on $\delta$: from $-10$ to $+10$~dB around $\sigma^2$, the loss decreases from 0.59 to 0.34~dB, and the detection probability at $-26$~dB is between 0.85 and 0.89 for the off-grid point target and between 0.86 and 0.90 for the extended target. A larger $\delta$ makes the nulls shallower, which costs nothing as long as the residual is below the noise. The filter does not depend on the modulation: with OFDM, i.e., 16-QAM on all the 512 subcarriers without pilot, the loss is 0.49~dB and the detection probability at $-26$~dB is 0.87 for both the point and the extended strong target, as for AFDM in the same run (0.88 and 0.87).

\subsection{Cancellation of the strong target and extended targets}\label{sec:ext}
Since the receiver knows $\mathbf s$, the strong target can also be estimated and cancelled before the MF. For a point strong target, the cancellation of one component leaves a residual of $-37.1$~dB per cell, the level of the noise, against $-26.0$~dB with the MF, i.e., it removes both the leakage and the data sidelobes without SNR loss. However, it requires a model of the strong target, that is not available for a vehicle with several unresolved scatterers. We consider the cancellation of one target (SIC), with the delay and the Doppler shift estimated by maximizing $|A|$ in a neighbourhood of the origin, and a greedy cancellation of $P$ components (CLEAN-$P$), where at each step a new component is found on the residual and the amplitudes of all the components are estimated jointly by least squares. Three models of the strong target are considered, all with unit power: a point target off the grid; an extended target with 10 scatterers with complex Gaussian amplitudes and offsets uniform within half a cell in delay and Doppler, i.e., not resolved; and a wide target with 10 scatterers over the delays from $-0.5$ to $1.5$, i.e., over two cells. For the wide target, the gated null set is extended to the offsets from $-1.5$ to $0.5$ in delay (MMF-gate2), excluding the points within one cell of the origin. We also consider the cancellation of one component followed by the gated filter (SIC + MMF-gate). In CLEAN, the search is restricted to the region of the strong target, so that the weak target is not cancelled. The detection probabilities for 10 scatterers, on $2\times10^4$ blocks, are given in Table~\ref{tab:ext}; the effect of the number of scatterers was evaluated with 3, 10 and 30 scatterers. For the wide target the statistic of the strong target has a heavy tail, and the 95\% intervals are wider, e.g., 0.24--0.38 for MMF-gate2 and 0.30--0.39 for CLEAN-6 at $-26$~dB.

\begin{table*}[t]
\centering
\caption{Detection Probability in the Gate of a Weak Target at $-26$ and $-22$~dB for Three Models of the Strong Target With 10 Scatterers ($2\times10^4$ Blocks)}\label{tab:ext}
\vspace{2mm}
\footnotesize
\begin{tabular}{@{}lccccccc@{}}
\toprule
Receiver & Loss (dB) & \multicolumn{2}{c}{Point} & \multicolumn{2}{c}{Extended} & \multicolumn{2}{c}{Wide}\\
 & & $-26$ & $-22$ & $-26$ & $-22$ & $-26$ & $-22$\\
\midrule
MF & 0 & 0.00 & 0.01 & 0.00 & 0.01 & 0.00 & 0.00\\
MMF-gate (38 nulls) & 0.45 & 0.86 & 1.00 & 0.86 & 1.00 & 0.00 & 0.00\\
MMF-gate2 (49 nulls) & 1.19 & 0.73 & 0.89 & 0.72 & 0.89 & 0.32 & 0.82\\
SIC & -- & \textbf{0.94} & \textbf{1.00} & 0.01 & 0.05 & 0.00 & 0.00\\
CLEAN-3 & -- & \textbf{0.94} & \textbf{1.00} & 0.58 & 0.99 & 0.00 & 0.01\\
CLEAN-6 & -- & 0.93 & \textbf{1.00} & 0.84 & \textbf{1.00} & \textbf{0.34} & \textbf{0.94}\\
SIC + MMF-gate & 0.45 & 0.89 & \textbf{1.00} & \textbf{0.87} & \textbf{1.00} & 0.00 & 0.00\\
\bottomrule
\end{tabular}
\end{table*}

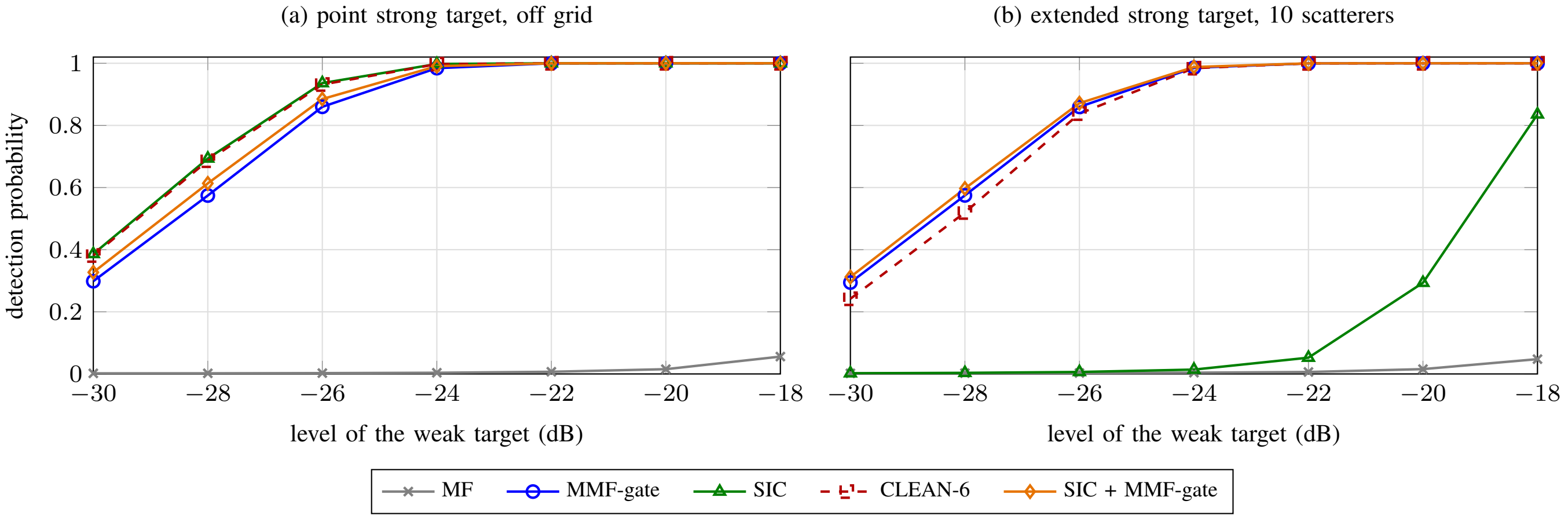
\begin{figure*}[t]
\centering
\begin{tikzpicture}
\begin{groupplot}[group style={group size=2 by 1, horizontal sep=8mm, y descriptions at=edge left},
  width=0.52\textwidth, height=5.2cm, xmin=-30, xmax=-18, ymin=0, ymax=1.02, xtick={-30,-28,...,-18},
  xlabel={level of the weak target (dB)}, grid=major, grid style={gray!25}, tick label style={font=\footnotesize}, label style={font=\footnotesize}]
\nextgroupplot[ylabel={detection probability}, title={\footnotesize (a) point strong target, off grid}]
\addplot[gray, thick, mark=x] table[x=rel, y=point_MF] {figs/fig_pd.dat};
\addplot[blue, thick, mark=o] table[x=rel, y=point_MMFgate] {figs/fig_pd.dat};
\addplot[green!50!black, thick, mark=triangle] table[x=rel, y=point_SIC1] {figs/fig_pd.dat};
\addplot[red!70!black, thick, dashed, mark=square] table[x=rel, y=point_CLEAN6] {figs/fig_pd.dat};
\addplot[orange!90!black, thick, mark=diamond] table[x=rel, y=point_SICpMMF] {figs/fig_pd.dat};
\nextgroupplot[title={\footnotesize (b) extended strong target, 10 scatterers},
  legend style={font=\scriptsize, at={(-0.07,-0.3)}, anchor=north, legend columns=5, cells={anchor=west}, /tikz/every even column/.append style={column sep=3mm}}]
\addplot[gray, thick, mark=x] table[x=rel, y=ext_MF] {figs/fig_pd.dat}; \addlegendentry{MF}
\addplot[blue, thick, mark=o] table[x=rel, y=ext_MMFgate] {figs/fig_pd.dat}; \addlegendentry{MMF-gate}
\addplot[green!50!black, thick, mark=triangle] table[x=rel, y=ext_SIC1] {figs/fig_pd.dat}; \addlegendentry{SIC}
\addplot[red!70!black, thick, dashed, mark=square] table[x=rel, y=ext_CLEAN6] {figs/fig_pd.dat}; \addlegendentry{CLEAN-6}
\addplot[orange!90!black, thick, mark=diamond] table[x=rel, y=ext_SICpMMF] {figs/fig_pd.dat}; \addlegendentry{SIC + MMF-gate}
\end{groupplot}
\end{tikzpicture}
\caption{Detection probability in the gate versus the level of the weak target ($P_{fa}=10^{-2}$, sensing SNR 10~dB, $2\times10^4$ blocks). (a) Point strong target, off the grid. (b) Extended strong target with 10 unresolved scatterers.}
\label{fig:pd}
\end{figure*}

The detection probability versus the level of the weak target is shown in Fig.~\ref{fig:pd}. For a point target, the cancellation is better than the gated filter (0.94 against 0.86 at $-26$~dB), because it has no SNR loss. For an extended target, the cancellation of one component fails, and CLEAN needs at least as many components as the resolvable structure of the target: at $-26$~dB, CLEAN-6 reaches 0.89, 0.84 and 0.80 with 3, 10 and 30 scatterers, whereas the gated filter reaches 0.86 in all cases. The detection probability of the gated filter does not depend on the number of scatterers, because the null set covers all the responses within half a cell of the origin without estimating them, and it requires one linear system per block instead of an iterative nonlinear search. The cancellation of one component followed by the gated filter combines the two: it is within 0.05 of the best receiver for a point target and the best one for an extended target, with 0.87 for 3, 10 and 30 scatterers; with 10 scatterers its gain over the gated filter is small but significant, 0.012 (95\% interval 0.006--0.018), and the gated filter is better than CLEAN-6 by 0.022 (0.007--0.036). The difference grows at a lower false alarm probability: with thresholds estimated on $3\times10^5$ blocks without the weak target, at $10^{-4}$ the detection probability at $-26$, $-24$ and $-22$~dB is 0.50, 0.87 and 0.99 for the gated filter, with or without SIC, and 0.13, 0.54 and 0.95 for CLEAN-6, whereas the MF with Taylor windows does not exceed 0.07 at $-14$~dB. From $10^{-2}$ to $10^{-4}$ the gated filter loses 2.1~dB and CLEAN-6 3.0~dB, because its residual, due to the model error, has a heavier tail than the noise.

For a wide target, the gated filter fails because its null set does not cover the delays of the target. With the extended set, its detection probability increases with the number of scatterers, whereas that of CLEAN-6 decreases from 0.81 to 0.11, but the loss of MMF-gate2 is large when the gate is close to the target. The cancellation of two or three components followed by MMF-gate2 combines the two: at $-26$~dB it reaches between 0.55 and 0.72 for any number of scatterers, whereas MMF-gate2 alone does not exceed 0.37; at $-22$~dB, CLEAN-6 is better with 3 and 10 scatterers (0.94 against 0.88 with 10).

\subsection{Extent and SNR of the strong target}\label{sec:extent}
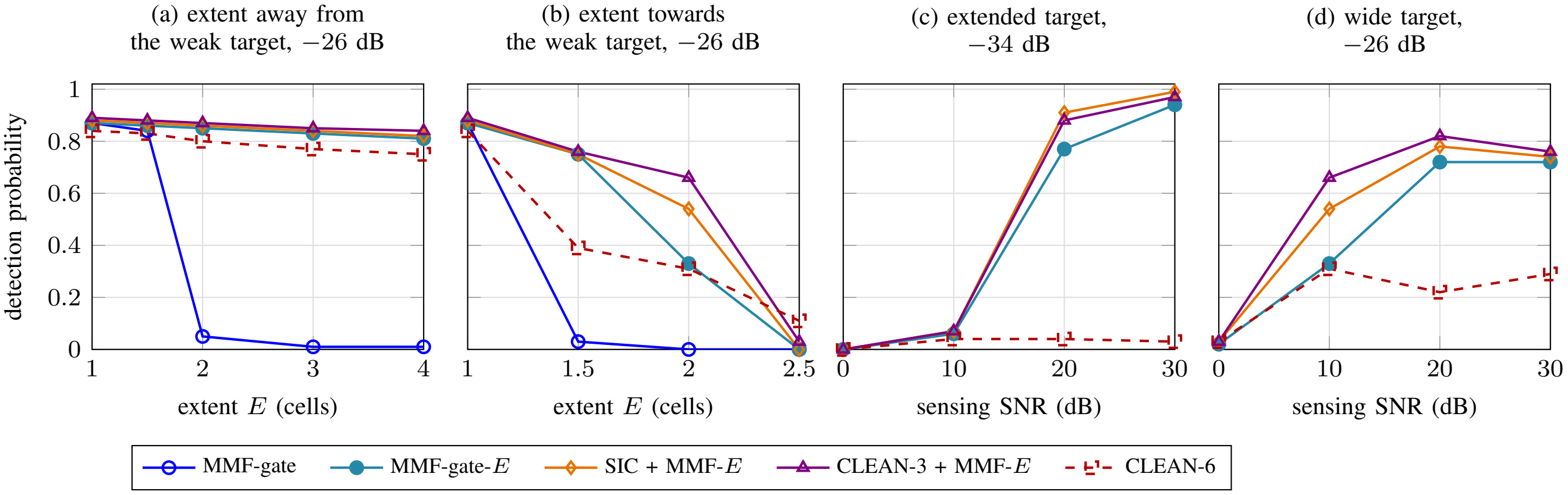
\begin{figure*}[t]
\centering
\begin{tikzpicture}
\pgfplotsset{st/.style={thick}}
\begin{groupplot}[group style={group size=4 by 1, horizontal sep=5mm, y descriptions at=edge left},
  width=0.295\textwidth, height=4.6cm, ymin=0, ymax=1.02, grid=major, grid style={gray!25},
  tick label style={font=\footnotesize}, label style={font=\footnotesize}, title style={font=\footnotesize, align=center}]
\nextgroupplot[ylabel={detection probability}, xlabel={extent $E$ (cells)}, xmin=1, xmax=4, xtick={1,2,3,4},
  title={(a) extent away from\\the weak target, $-26$~dB}]
\addplot[blue, thick, mark=o] table[x=E, y=gate] {figs/fig_extent.dat};
\addplot[cyan!60!black, thick, mark=*] table[x=E, y=gateE] {figs/fig_extent.dat};
\addplot[orange!90!black, thick, mark=diamond] table[x=E, y=sicE] {figs/fig_extent.dat};
\addplot[violet, thick, mark=triangle] table[x=E, y=cl3E] {figs/fig_extent.dat};
\addplot[red!70!black, thick, dashed, mark=square] table[x=E, y=cl6] {figs/fig_extent.dat};
\nextgroupplot[xlabel={extent $E$ (cells)}, xmin=1, xmax=2.5, xtick={1,1.5,2,2.5},
  title={(b) extent towards\\the weak target, $-26$~dB}]
\addplot[blue, thick, mark=o] table[x=E, y=gate] {figs/fig_extentf.dat};
\addplot[cyan!60!black, thick, mark=*] table[x=E, y=gateE] {figs/fig_extentf.dat};
\addplot[orange!90!black, thick, mark=diamond] table[x=E, y=sicE] {figs/fig_extentf.dat};
\addplot[violet, thick, mark=triangle] table[x=E, y=cl3E] {figs/fig_extentf.dat};
\addplot[red!70!black, thick, dashed, mark=square] table[x=E, y=cl6] {figs/fig_extentf.dat};
\nextgroupplot[xlabel={sensing SNR (dB)}, xmin=0, xmax=30, xtick={0,10,20,30},
  title={(c) extended target,\\$-34$~dB}]
\addplot[cyan!60!black, thick, mark=*] table[x=snr, y=eE] {figs/fig_snr.dat};
\addplot[orange!90!black, thick, mark=diamond] table[x=snr, y=eS] {figs/fig_snr.dat};
\addplot[violet, thick, mark=triangle] table[x=snr, y=eC3] {figs/fig_snr.dat};
\addplot[red!70!black, thick, dashed, mark=square] table[x=snr, y=eC6] {figs/fig_snr.dat};
\nextgroupplot[xlabel={sensing SNR (dB)}, xmin=0, xmax=30, xtick={0,10,20,30},
  title={(d) wide target,\\$-26$~dB},
  legend style={font=\scriptsize, at={(-1.62,-0.36)}, anchor=north, legend columns=5, cells={anchor=west}, /tikz/every even column/.append style={column sep=3mm}}]
\addlegendimage{blue, thick, mark=o}\addlegendentry{MMF-gate}
\addplot[cyan!60!black, thick, mark=*] table[x=snr, y=wE] {figs/fig_snr.dat}; \addlegendentry{MMF-gate-$E$}
\addplot[orange!90!black, thick, mark=diamond] table[x=snr, y=wS] {figs/fig_snr.dat}; \addlegendentry{SIC + MMF-$E$}
\addplot[violet, thick, mark=triangle] table[x=snr, y=wC3] {figs/fig_snr.dat}; \addlegendentry{CLEAN-3 + MMF-$E$}
\addplot[red!70!black, thick, dashed, mark=square] table[x=snr, y=wC6] {figs/fig_snr.dat}; \addlegendentry{CLEAN-6}
\end{groupplot}
\end{tikzpicture}
\caption{Detection probability in the gate of the weak target ($2\times10^4$ blocks). (a), (b) Versus the extent $E$ of the strong target with 10 scatterers, at a sensing SNR of 10~dB; the loss of MMF-gate-$E$ grows from 0.45 to 0.73~dB in (a) and from 1.07 to 1.51~dB in (b). (c), (d) Versus the sensing SNR for the extended target and a weak target at $-34$~dB, and for the wide target and a weak target at $-26$~dB.}
\label{fig:extent}
\end{figure*}

We now vary the extent $E$ of the strong target in delay, with 10 scatterers over $E$ cells, in two ways: the extent grows away from the weak targets, with the near edge at $+0.5$ cell as for the extended target (``back''), or towards them, from $-0.5$ to $E-0.5$ (``fwd''; $E=2$ is the wide target). The null set of MMF-gate-$E$ covers the offsets of all the scatterers, $\Delta_l$ in (\ref{eq:cg}) from $0.5-E$ to $0.5$ (back) or from $-0.5$ to $E-0.5$ (fwd), excluding the points with a delay smaller than 1, and it is also used after the cancellation; CLEAN searches over the extent. The sensing SNR is the ratio between the power of the strong target and that of the noise per sample, and $\delta$ follows it. The results, on $2\times10^4$ blocks, are in Fig.~\ref{fig:extent}.

When the extent grows away from the weak targets, the nominal gated filter fails from $E=2$, because the scatterers beyond its null set leak into the gate, whereas the filter with the null set matched to the extent loses at most 0.06 in detection probability up to $E=4$, at a loss of 0.45 to 0.73~dB, and CLEAN-6 degrades faster (0.84 to 0.75). When the extent grows towards the weak targets, the gates come within one cell of the body of the target, where its response cannot be nulled without nulling the weak target: the matched null set gives 0.75 at $E=1.5$, 0.33 at $E=2$ and nothing at $E=2.5$, where only the cancellation helps. Therefore, the gated filter needs the weak target to be more than about one cell from the near edge of the strong one, and the tracker, which knows the extent of the strong target, can choose the null set accordingly.

As the SNR grows, the gated filter improves, whereas CLEAN-6 leaves a model error that does not decrease: at 30~dB a target 34~dB weaker than the extended strong target is detected with a probability of 0.94 by the gated filter, 0.99 by SIC + MMF-$E$ and 0.03 by CLEAN-6, and the loss of the gated filter grows from 0.34 to 0.65~dB, because the nulls become deeper. For the wide target the gated receivers saturate at 20 and 30~dB, because of the gates within one cell of the target.

Finally, we added to the extended strong target a clutter of 40 scatterers with delays from 0.5 to 12 cells, Doppler shifts within half a bin of zero, and a total power of $-30$ or $-20$~dB. The clutter in the gate is not nulled and adds to the noise: the detection probability of the gated filter at $-26$~dB decreases from 0.87 to 0.82 and 0.07, respectively, and to 0.71 at $-22$~dB with $-20$~dB of clutter. Therefore, the strong clutter components must be included in the null set, as the strong targets, or separated in Doppler over several blocks.

\subsection{Coherent processing of several blocks}\label{sec:cpi}
\begin{figure}[t]
\centering
\begin{tikzpicture}
\begin{axis}[width=\columnwidth, height=5.4cm, xmode=log, log basis x=2, xmin=0.8, xmax=80, xtick={1,4,16,64}, xticklabels={1,4,16,64},
  ymin=-44, ymax=-20, ytick={-44,-40,...,-20}, unbounded coords=jump,
  xlabel={number of blocks $K$ in the CPI}, ylabel={weakest level with $P_d\ge0.9$ (dB)}, grid=major, grid style={gray!25},
  tick label style={font=\footnotesize}, label style={font=\footnotesize},
  legend style={font=\scriptsize, at={(0.5,-0.33)}, anchor=north, legend columns=2, cells={anchor=west}, /tikz/every even column/.append style={column sep=3mm}}]
\addplot[blue, thick, mark=*] table[x=K, y=mmf0] {figs/fig_cpi.dat}; \addlegendentry{MMF-gate + Ts, $b=0$}
\addplot[red!70!black, thick, dashed, mark=square*] table[x=K, y=tft0] {figs/fig_cpi.dat}; \addlegendentry{MF + Tft, $b=0$}
\addplot[blue, thick, dotted, mark=o] table[x=K, y=mmf4] {figs/fig_cpi.dat}; \addlegendentry{MMF-gate + Ts, $b=4$}
\addplot[red!70!black, thick, dotted, mark=square] table[x=K, y=tft4] {figs/fig_cpi.dat}; \addlegendentry{MF + Tft, $b=4$}
\addplot[gray, thick, dashdotted, mark=triangle] table[x=K, y=ts4] {figs/fig_cpi.dat}; \addlegendentry{MF + Ts, $b=4$}
\addplot[green!50!black, thick, mark=diamond*] table[x=K, y=sict0] {figs/fig_cpi.dat}; \addlegendentry{SIC + Tft, $b=0$}
\addplot[orange!90!black, thick, dashed, mark=x, mark size=3pt] table[x=K, y=sicm0] {figs/fig_cpi.dat}; \addlegendentry{SIC + MMF-gate + Ts, $b=0$}
\node[font=\scriptsize, blue, anchor=west] at (axis cs:64,-42) {$\le$};
\end{axis}
\end{tikzpicture}
\caption{Weakest level of the weak target detected with a probability of 0.9 versus the number of blocks $K$ in the CPI, for a weak target in the same CPI Doppler bin as the extended strong target ($b=0$) and 4 bins away ($b=4$); a missing marker means that the probability of 0.9 is not reached at $-22$~dB ($P_{fa}=10^{-2}$, sensing SNR 10~dB per sample, 4000 CPIs). Ts: Taylor window in slow time; Tft: Taylor windows in fast time and slow time; SIC: cancellation of one component estimated over the CPI; $\le$: lowest level simulated.}
\label{fig:cpi}
\end{figure}
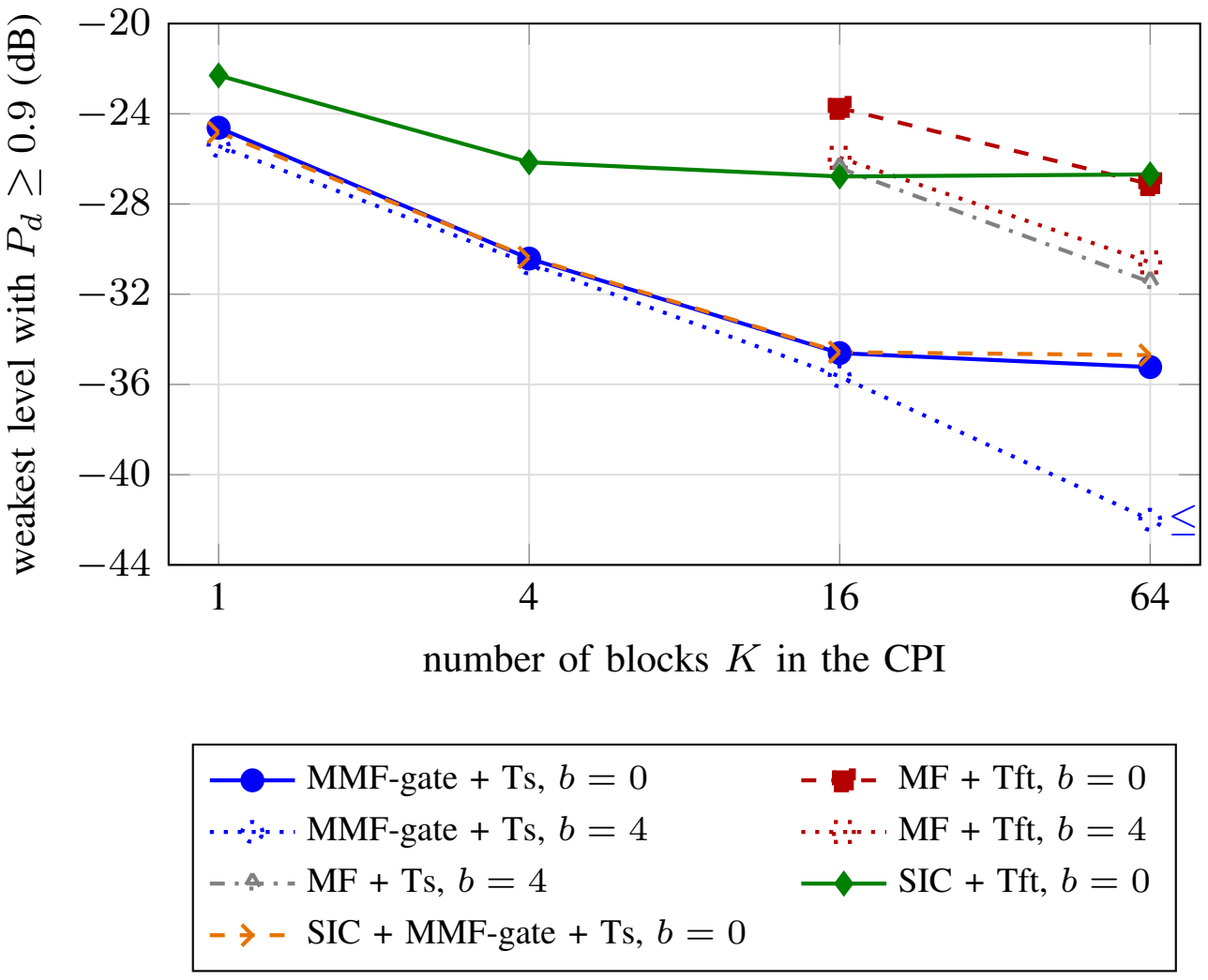

A vehicular radar integrates a coherent processing interval (CPI) of $K$ blocks. The data of different blocks are independent, so that the data sidelobes add incoherently, whereas the targets add coherently, i.e., the data sidelobes decrease by $10\log_{10}K$ with respect to the targets, and the Doppler shift is resolved in slow time, with bins of $1/(KN_T)$ cycles per sample, where $N_T=548$ is the length of a block with the cyclic prefix; at 28~GHz and 7.68~MHz a CPI bin is $75/K$~m/s, i.e., 1.17~m/s for $K=64$. The CPI map is
\begin{equation}
A(l,u)=\sum_{k=0}^{K-1}w_k\,e^{-j2\pi uk/K}A_k\!\left(l,\frac{u}{KN_T}\right),
\label{eq:cpi}
\end{equation}
where $A_k$ is (\ref{eq:caf}) for the $k$-th block with its own filter $\mathbf h_k$ and $w_k$ is a window in slow time. The gate has $3\times3$ cells of delay and CPI Doppler bins, with a prediction error uniform in $\{-1,0,1\}$, and the null set of each block is (\ref{eq:cg}) at the Doppler shifts $u/(KN_T)$ of the gate. The strong target is extended, with 10 scatterers that have the same Doppler shift, off the CPI grid, and the weak target is $b$ CPI bins away from it. We compare the MF, the MF with a Taylor window in slow time (MF + Ts), the MF with Taylor windows in fast time, on the spectrum of the reference, and in slow time (MF + Tft), and the gated filter with a Taylor window in slow time (MMF-gate + Ts). The weakest level of the weak target that is detected with a probability of 0.9, on 4000 CPIs with levels from $-42$ to $-22$~dB, is shown in Fig.~\ref{fig:cpi}.

With $K=1$ only the gated filter detects the weak target, at $-24.6$~dB. When the weak target has the same Doppler shift as the strong one ($b=0$), the slow-time window does not separate them, and the MF needs the fast-time window, that reduces the off-grid leakage in delay but not the data sidelobes, that decrease with $K$: MF + Tft reaches $-23.7$ and $-27.1$~dB with $K=16$ and 64, whereas the gated filter removes both and reaches $-34.6$ and $-35.2$~dB, limited by the residual of the strong target in the same Doppler bin, that is coherent over the blocks. Over the CPI the SNR of the strong target is $10\log_{10}K$ higher, so that its cancellation is more accurate: we estimate one component over the $K$ blocks, on the echo without the weak target, which slightly favours it, and subtract it from every block (SIC). For the extended target, the unresolved scatterers leave a residual, and SIC + Tft saturates at $-26.7$~dB, whereas SIC + MMF-gate + Ts is within 0.5~dB of the gated filter. For a point strong target the cancellation is better: with $K=16$ and 64, SIC + Ts reaches $-37.3$ and $-42$~dB, SIC + MMF-gate + Ts $-35.8$ and $-42$~dB, the gated filter $-34.8$ and $-35.2$~dB, and MF + Tft $-26.0$ and $-28.1$~dB. With the weak target 4 bins away and $K=64$, MF + Tft reaches $-30.6$~dB and SIC + Tft $-39.2$~dB, whereas the gated filter detects a target at $-42$~dB, the lowest level simulated, with a probability of 0.97. Therefore, over a CPI the gated filter detects targets 7 to more than 11~dB weaker than the MF with windows, and 8.5~dB weaker than the cancellation for an extended strong target with the same radial velocity, e.g., within 2.3~m/s for $K=64$; SIC followed by the gated filter is within 1.5~dB of the best receiver in all the cases, at a cost per CPI that grows as $K$.

\subsection{Tracker errors, several tracks and several strong targets}\label{sec:trk}
In this subsection the strong target is extended, with 10 scatterers, and the region is extended to the delays $2$--$12$ and the Doppler shifts from $-4$ to $4$ bins, so that the gates are rarely cut at the border and have more nulls than with the region of the point-target results. The predicted cell is the true one plus the rounded Gaussian error $\sigma_e\,\mathcal N(0,1)$ in each dimension, kept in the region, and $10^4$ blocks are simulated.

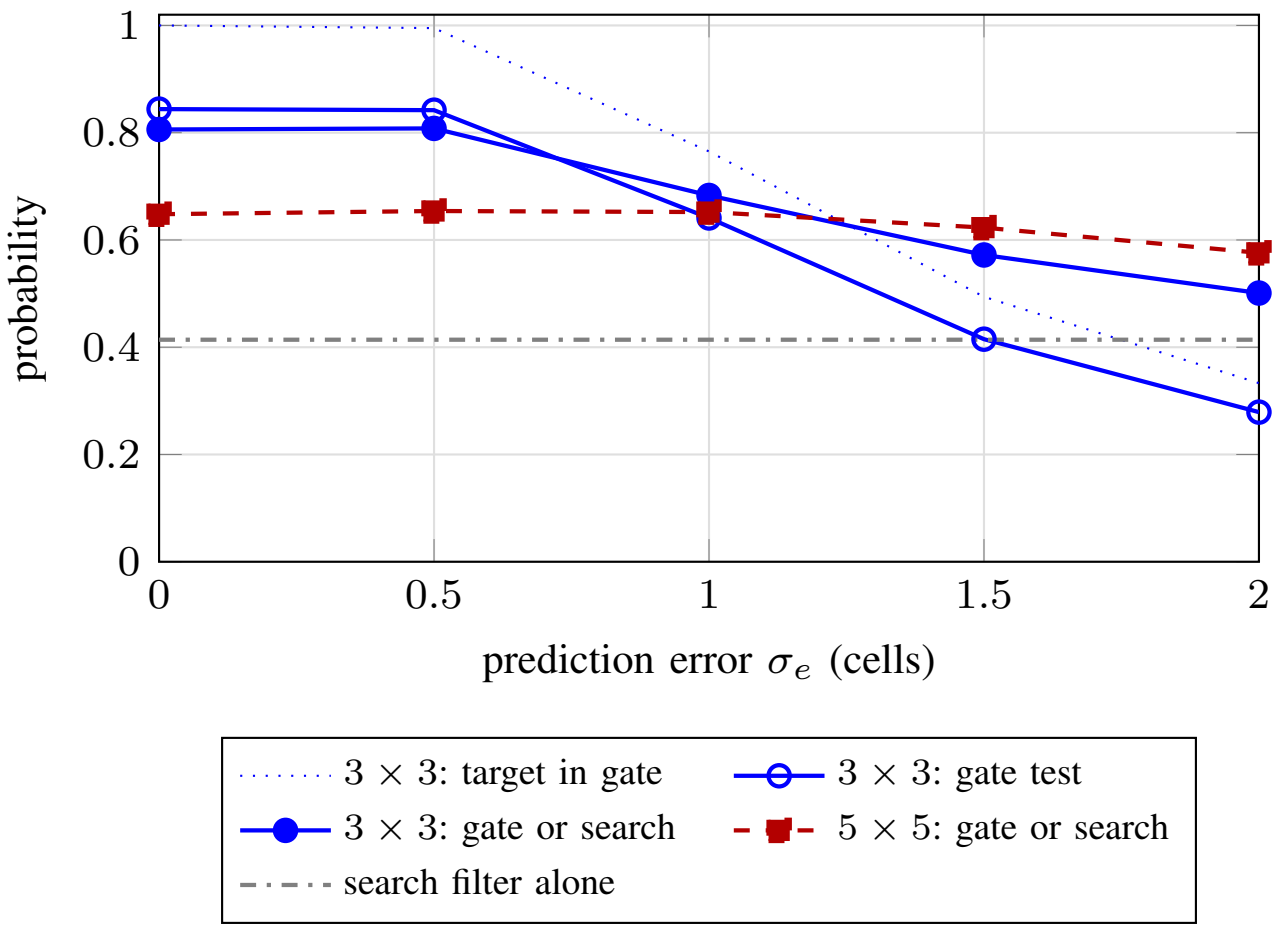
\begin{figure}[t]
\centering
\begin{tikzpicture}
\begin{axis}[width=\columnwidth, height=5.2cm, xmin=0, xmax=2, ymin=0, ymax=1.02, xtick={0,0.5,...,2},
  xlabel={prediction error $\sigma_e$ (cells)}, ylabel={probability}, grid=major, grid style={gray!25},
  legend style={font=\scriptsize, at={(0.5,-0.32)}, anchor=north, legend columns=2, cells={anchor=west}, /tikz/every even column/.append style={column sep=3mm}}, tick label style={font=\footnotesize}, label style={font=\footnotesize}]
\addplot[blue, thin, dotted, mark=none] table[x=sigma, y=in3] {figs/fig_trk.dat}; \addlegendentry{$3\times3$: target in gate}
\addplot[blue, thick, mark=o] table[x=sigma, y=gate3] {figs/fig_trk.dat}; \addlegendentry{$3\times3$: gate test}
\addplot[blue, thick, mark=*] table[x=sigma, y=or3] {figs/fig_trk.dat}; \addlegendentry{$3\times3$: gate or search}
\addplot[red!70!black, thick, dashed, mark=square*] table[x=sigma, y=or5] {figs/fig_trk.dat}; \addlegendentry{$5\times5$: gate or search}
\addplot[gray, thick, dashdotted] table[x=sigma, y=search] {figs/fig_trk.dat}; \addlegendentry{search filter alone}
\end{axis}
\end{tikzpicture}
\caption{Probability that the weak target is in the gate, and detection probability at $-26$~dB versus the standard deviation $\sigma_e$ of the prediction error, for a $3\times3$ and a $5\times5$ gate, with and without the search filter; with the search filter, the total false alarm probability of the two tests is $10^{-2}$ (extended strong target, $10^4$ blocks). The loss is 0.44--0.54~dB for the $3\times3$ gate and 0.88--1.06~dB for the $5\times5$ gate.}
\label{fig:trk}
\end{figure}

The results are in Fig.~\ref{fig:trk}, where the combination of the gate and search tests has a total false alarm probability of $10^{-2}$, i.e., each test is set at about $5\times10^{-3}$. With the $3\times3$ gate, the detection probability does not change up to $\sigma_e=0.5$ cell, because the target is in the gate in 99.5\% of the blocks; the gate test alone gives 0.84 and the combination 0.81. For larger errors the target leaves the gate, and the search filter detects it with its lower sensitivity: the combination keeps 0.68 at $\sigma_e=1$ and 0.50 at $\sigma_e=2$, against 0.64 and 0.28 for the gate alone, and above 0.97 at $-22$~dB for every $\sigma_e$. The $5\times5$ gate has twice the loss and is better only for $\sigma_e\ge1.5$, i.e., the gate should be matched to the accuracy of the tracker.

In the model above the prediction errors are independent from block to block. We also simulated a closed loop, in which an $\alpha$-$\beta$ tracker ($\alpha=0.5$, $\beta=0.2$) predicts the delay, and an $\alpha$ filter the Doppler shift, from the peaks of the previous detections on a half-cell grid; the weak target moves with up to 0.15 delay cells per update, its delay is off the grid, the track is lost after three consecutive misses, each test has a false alarm probability of $5\times10^{-3}$, and 1000 tracks of 30 updates are simulated with the extended strong target. The RMS prediction error is 0.19--0.31 cell, so that the target is in the gate in more than 99\% of the updates. At $-24$ and $-22$~dB the detection rate is 0.94 and 1.00, and the track is kept for 30 updates in 98.5\% and 100\% of the runs; at $-26$~dB the detection rate drops to 0.59 and the track is kept in 59\% of the runs, because of the straddle loss of the off-grid delay, of up to 3.9~dB, and of the lower false alarm probability. A new weak target is first detected by the search filter, with a probability per block of 0.36, 0.72 and 0.97 at $-26$, $-24$ and $-22$~dB; with a confirmation of two detections in three blocks, a track is initiated at $-26$~dB after 7.6 blocks on average, and within 30 blocks, i.e., 2.1~ms, with a probability of 0.99; a false track, that needs two false alarms in neighbouring cells within three blocks, occurs about once every $10^5$ blocks, i.e., 7~s, and it is dropped after three misses. Therefore, the gated filter and the tracker work in a closed loop for a weak target about 24~dB below the strong one, and the off-grid delay of the weak target costs about 2~dB.

With $Q=1$, 2, 4 and 6 tracks at random cells of the region ($\sigma_e=0.5$, $3\times3$ gates), the joint filter has 47 to 189 nulls, its loss grows from 0.52 to 1.93~dB, and its detection probability at $-26$~dB decreases from 0.82 to 0.63, whereas one filter per track keeps the loss (0.52--0.53~dB) and the detection probability (0.82--0.84) of a single track for any $Q$, at a cost that grows as $Q$ instead of $Q^2$. Finally, a second extended strong target is at the delays $12$--$14$ and Doppler shifts from $-6$ to $6$ bins, outside the region but within a few cells of it; its leakage hides the weak target, and a filter that nulls only the first strong target is as poor as the MF (0.00). With the null set of both (\ref{eq:cg}), the detection probability is 0.62, at a loss of 0.90~dB. The tracker must therefore provide the predicted cells of all the strong targets near the region, that it tracks anyway.

\subsection{Estimation accuracy}\label{sec:rmse}
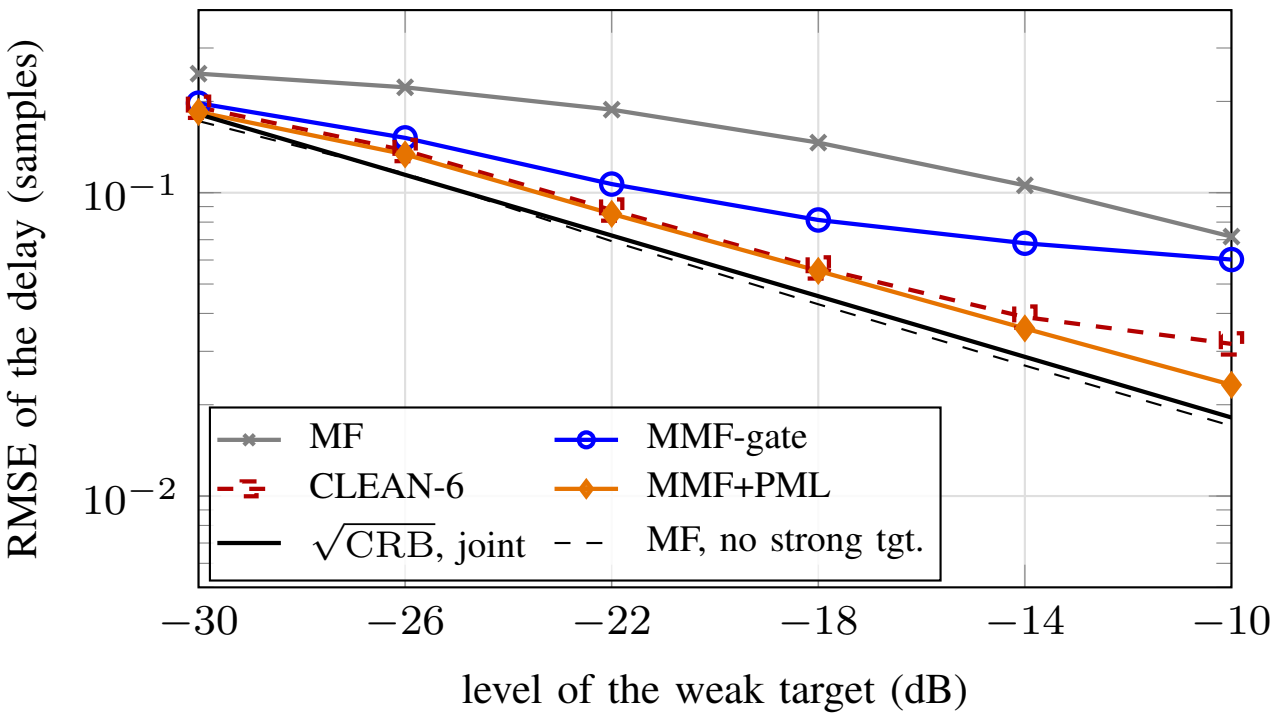
\begin{figure}[t]
\centering
\begin{tikzpicture}
\begin{axis}[width=0.95\columnwidth, height=5.4cm, xmin=-30, xmax=-10, ymode=log, ymin=0.005, ymax=0.4, xtick={-30,-26,...,-10},
  xlabel={level of the weak target (dB)}, ylabel={RMSE of the delay (samples)}, grid=major, grid style={gray!25},
  legend style={font=\scriptsize, at={(0.01,0.01)}, anchor=south west, cells={anchor=west}, legend columns=2, inner sep=1pt, row sep=-1pt, column sep=3pt, fill=white, fill opacity=0.85, text opacity=1}, legend image post style={scale=0.7}, tick label style={font=\footnotesize}, label style={font=\footnotesize}]
\addplot[gray, thick, mark=x] table[x=rel, y=MF] {figs/fig_rmse.dat}; \addlegendentry{MF}
\addplot[blue, thick, mark=o] table[x=rel, y=MMFgate] {figs/fig_rmse.dat}; \addlegendentry{MMF-gate}
\addplot[red!70!black, thick, dashed, mark=square] table[x=rel, y=CLEAN6] {figs/fig_rmse.dat}; \addlegendentry{CLEAN-6}
\addplot[orange!90!black, thick, mark=diamond*] table[x=rel, y=PML] {figs/fig_rmse.dat}; \addlegendentry{MMF+PML}
\addplot[black, thick] table[x=rel, y=crbj] {figs/fig_rmse.dat}; \addlegendentry{$\sqrt{\mathrm{CRB}}$, joint}
\addplot[black, thin, dashed] table[x=rel, y=oracle] {figs/fig_rmse.dat}; \addlegendentry{MF, no strong tgt.}
\end{axis}
\end{tikzpicture}
\caption{RMSE of the delay of the weak target versus its level, without the outliers (errors larger than half a cell), and square root of the median joint CRB (extended strong target with 10 scatterers, 3000 blocks).}
\label{fig:rmse}
\end{figure}

After the detection, the tracker needs the delay and the Doppler shift of the weak target. We estimate them as the maximum of $|A(\tau,\nu)|^2$ in the gate, on a grid with a step of 0.1 cell refined by a Nelder-Mead search, with the weak target off the grid by $\mathcal U(-0.5,0.5)$ cell in both dimensions, and compare the error with the CRB for a weak target alone and with the CRB in the presence of the strong target, whose amplitudes, delays and Doppler shifts are unknown nuisance parameters (joint CRB), computed from the Schur complement of the Fisher information. The mismatched filter distorts the main lobe of the weak target, so that its estimate is biased. We therefore also consider a second stage, MMF+PML, that starts from the estimate of the gated filter and maximizes the projected likelihood
\begin{equation}
(\hat\tau,\hat\nu)=\arg\max_{(\tau,\nu)\in\mathcal G}\frac{|\mathbf c^{\Hh}\mathbf P^\perp\mathbf z|^2}{\mathbf c^{\Hh}\mathbf P^\perp\mathbf c},
\label{eq:pml}
\end{equation}
where $\mathbf c=\mathbf J(\tau,\nu)\mathbf s$ and $\mathbf P^\perp$ projects out the dominant subspace of the responses $\mathbf J(\tau',\nu')\mathbf s$ of the strong target on a quarter-cell grid within three quarters of a cell of its predicted cell (19 of 49 singular values above $10^{-2}$ of the largest). The RMSE of the delay for the extended strong target, on 3000 blocks, is shown in Fig.~\ref{fig:rmse}; an error larger than half a cell in either dimension is counted as an outlier and excluded from the RMSE.

At $-18$~dB the MF has 18.5\% of outliers, because the peak of the strong target dominates the gate, whereas the gated filter has 0.8\%. The gated filter detects the target, but its delay error saturates at 0.06 samples, 3.5 times the joint CRB at $-10$~dB, because of the distortion of the main lobe; the cancellation of one component does not change this, and CLEAN-6 is limited by the residual of the strong target to 1.8 times the CRB. With the projected likelihood (\ref{eq:pml}), the error is within 1.3 and 1.1 times the joint CRB in delay and Doppler at $-10$~dB (0.023 samples and 0.019 bins, against 0.018), and within 1.2 at $-18$~dB, with 0.5\% of outliers. The joint CRB is close to the CRB of the weak target alone, i.e., the strong target, whose responses are known up to its parameters, costs little information, and the results for a point strong target are similar. The residual gap is due to the weak targets closest to the strong one: in the delay cells $l\ge3$ (88\% of the blocks), the RMSE of MMF+PML at $-10$~dB is 0.0183 samples, against a joint CRB of 0.0181, i.e., the estimator is efficient, whereas in the cell $l=2$ the projection removes a fraction of the response of the weak target, and the error is 0.045 samples. The gated filter is therefore used for the detection, and (\ref{eq:pml}), at the cost of one projection on a subspace of dimension 19 and about 100 evaluations of the criterion, for the estimation.

\subsection{Complexity}\label{sec:cx}
The Gram matrix from the AF (\ref{eq:gaf}) is exact on integer cells; on the half-cell set (1000 blocks) it changes the loss from 0.445 to 0.451~dB, the residual of the strong target in the gate from $-49.7$ to $-46.9$~dB, below the noise, and the detection probability at $-26$~dB from 0.86 to 0.84.

The number of operations per block is given in Table~\ref{tab:cx}, together with the run time of our implementation on one core; the MF map on the gate, which is common to all the receivers (54~kCMAC), is not included. Each component of CLEAN requires a coarse search, about 100 evaluations of the objective, each with an inverse FFT, and a least-squares fit.

\begin{table}[t]
\centering
\caption{Complexity per Block ($N=512$, Average Over 50 Blocks, Extended Target With 10 Scatterers for CLEAN)}\label{tab:cx}
\vspace{2mm}
\footnotesize
\begin{tabular}{@{}lccc@{}}
\toprule
Receiver & Evaluations & kCMAC & Time, one core (ms)\\
\midrule
MMF-gate (39 nulls) & -- & 575 & 3.4\\
MMF-gate2 (50 nulls) & -- & 881 & 4.8\\
SIC (CLEAN-1) & 113 & 480 & 5.5\\
CLEAN-3 & 292 & 1263 & 18.8\\
CLEAN-6 & 580 & 2546 & 40.9\\
SIC + MMF-gate & 113 & 1055 & 8.9\\
\bottomrule
\end{tabular}
\end{table}

The gated filter has about the cost of SIC and one quarter of that of CLEAN-6, which is the only cancellation that approaches its detection probability for an extended target, and it is a fixed sequence of linear operations that does not depend on the echo, whereas CLEAN is an iterative search that can only start after the echo is received. In real time, the filter has to be computed for every block and every track: with a block duration of 71~$\mu$s, 575~kCMAC per block correspond to 8~GCMAC/s per track, against 36~GCMAC/s for CLEAN-6, so that a parallel implementation, e.g., on a graphics processor or a field-programmable gate array, is required. Adaptive pulse compression \cite{blunt2006}, that needs no tracker, computes from the echo one filter per cell of the region; in its standard form each filter requires the solution of an $N\times N$ system, about $N^3/6\approx2\times10^7$~CMAC, so that the 45 cells of the region and two iterations require about $2\times10^9$~CMAC per block, more than 3000 times the gated filter.

\subsection{Receive windows and reciprocal filtering}\label{sec:win}
\begin{figure}[t]
\centering
\begin{tikzpicture}
\begin{axis}[width=\columnwidth, height=6.4cm, xmin=-0.5, xmax=13.5, ymin=-0.03, ymax=1.1,
  xlabel={SNR loss (dB)}, ylabel={detection probability at $-18$~dB}, grid=major, grid style={gray!25},
  tick label style={font=\footnotesize}, label style={font=\footnotesize},
  legend style={font=\scriptsize, at={(0.97,0.97)}, anchor=north east, cells={anchor=west}}]
\addplot[only marks, mark=*, blue, mark size=2pt] coordinates {
 (0,0.05) (3.52,0.24) (1.82,0.56) (9.28,0.03) (12.47,0.02) (2.74,0.12) (6.26,0.09) (4.56,0.17) (0.45,1.00)};
\addlegendentry{point strong target}
\addplot[only marks, mark=o, red!70!black, mark size=2.4pt, thick] coordinates {
 (0,0.05) (3.52,0.06) (1.82,0.14) (9.28,0.01) (12.47,0.01) (2.74,0.06) (6.26,0.02) (4.56,0.03) (0.45,1.00)};
\addlegendentry{extended strong target}
\begin{scope}[font=\scriptsize, gray]
\node[black, anchor=west] at (axis cs:0.75,1.0) {MMF-gate};
\node[black, anchor=west] at (axis cs:2.1,0.56) {MF + Taylor};
\node[black, anchor=south west] at (axis cs:3.6,0.26) {MF + Hann};
\node[black, anchor=south] (lt) at (axis cs:5.6,0.42) {LMMSE + Taylor}; \draw (lt.south) -- (axis cs:4.6,0.19);
\node[black, anchor=south] (l) at (axis cs:1.3,0.27) {LMMSE}; \draw (l.south) -- (axis cs:2.7,0.13);
\node[black, anchor=south] (lh) at (axis cs:8.2,0.17) {LMMSE + Hann}; \draw (lh.south west) -- (axis cs:6.35,0.10);
\node[black, anchor=south] at (axis cs:0,0.09) {MF};
\node[black, anchor=south] at (axis cs:9.28,0.06) {RF};
\node[black, anchor=south] at (axis cs:12.3,0.06) {RF + Hann};
\end{scope}
\end{axis}
\end{tikzpicture}
\caption{Detection probability in the gate of a weak target at $-18$~dB versus the SNR loss, for the MF and the reciprocal (RF) and LMMSE filters with and without Hann and Taylor windows, and for the gated MMF ($2\times10^4$ blocks). At $-26$~dB the detection probability is 0.88 for the gated MMF and does not exceed 0.03 for all the other receivers.}
\label{fig:win}
\end{figure}
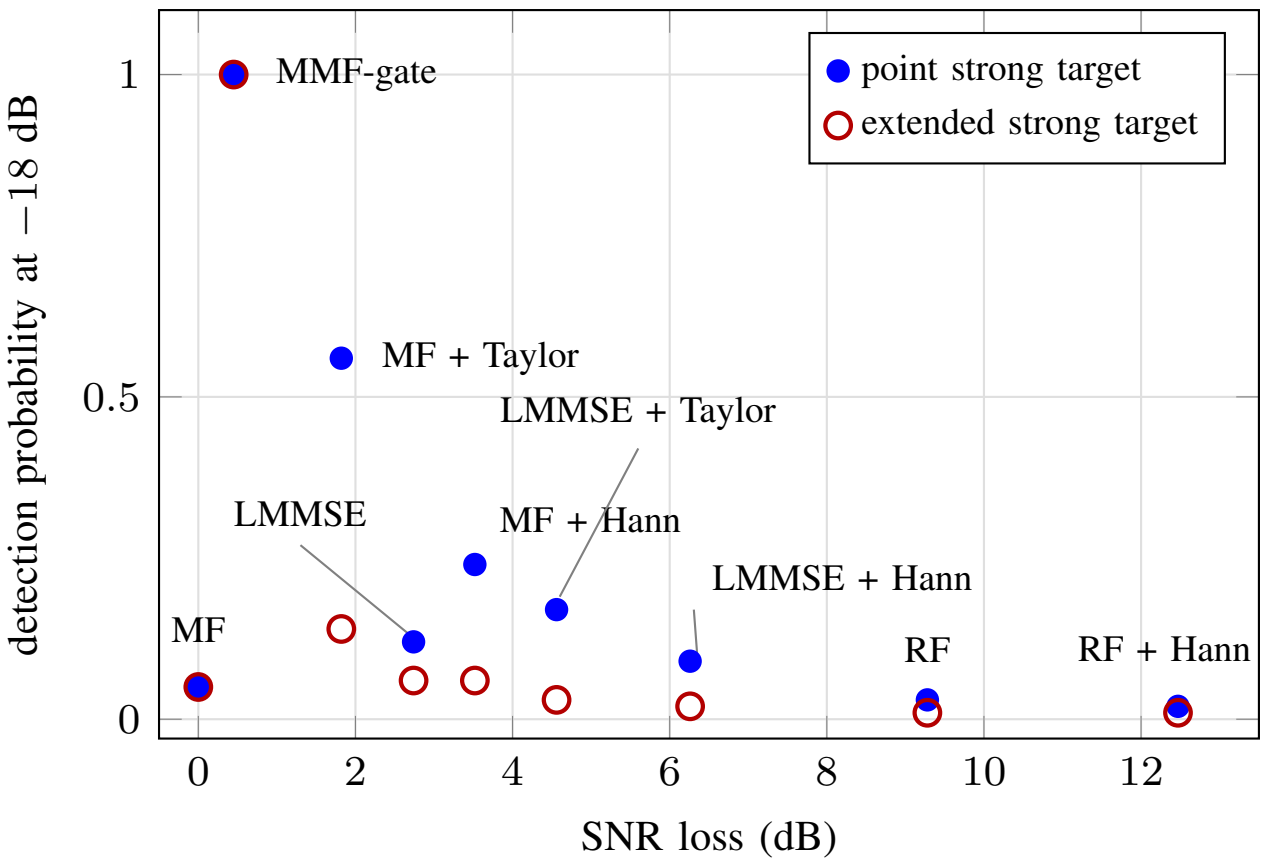

The usual alternative to a mismatched filter is a taper: a window $\mathbf W_f$ on the spectrum of the reference, for the delay, and a window $\mathbf w$ on the echo, for the Doppler shift, i.e., $A(l,k)=\sum_n w_n z_n[\mathbf J(l,k/N)\mathbf h]^*_n$ with $\mathbf h=\mathbf F^{\Hh}\mathbf W_f\mathbf H$. With $\mathbf H=\mathbf F\mathbf s$ (MF), a window reduces the leakage (\ref{eq:dir}) of the strong target, but not the data sidelobes. The reciprocal filter (RF), $H_m=S_m/|S_m|^2$, and its regularized version (LMMSE), $H_m=S_m/(|S_m|^2+N\sigma^2)$ \cite{keskin2025}, remove the data sidelobes in delay, but only at zero Doppler: a Doppler shift moves the spectrum of the echo with respect to $\mathbf H$, and the ratio of two spectra with Rayleigh-like magnitudes has a heavy tail; for the same reason the RF has a loss of 9.3~dB. We consider the Hann window and the Taylor window ($\bar n=4$, $-35$~dB) in both dimensions; the results are in Fig.~\ref{fig:win}.

The best of these receivers, the MF with a Taylor window, reaches 0.56 at $-18$~dB for a point strong target and 0.14 for an extended one: the window lowers the leakage, at a loss of 1.8--3.5~dB, but the data sidelobes, at $-28.4$~dB per cell, remain. The gated MMF removes both the leakage and the data sidelobes in the gate at a loss of 0.45~dB, because it is designed for the transmitted block and for the region of interest, whereas a window is the same for every block and every region.

\subsection{Comparison with a learned detector}\label{sec:cnn}
A learned detector that does not use the block does not require a filter per block. We trained a convolutional neural network (CNN; three convolutional and two fully connected layers, $10^6$ parameters) on $1.8\times10^5$ MF maps in dB with half-cell spacing, with the gate as a second input channel and weak targets between $-32$ and $-16$~dB, and tested it with a false alarm probability of $10^{-2}$ on 4000 blocks. At $-26$~dB the CNN detects the weak target with a probability of 0.06, against 0.86 for the gated filter, and at $-20$~dB 0.44, against 0.01 for the MF: it learns the leakage of the strong target, that is deterministic once the offset is known, but it cannot remove the data sidelobes, that depend on the block.

\section{Conclusion}\label{sec:con}
We have studied a mismatched filter for AFDM monostatic sensing whose null set is given by the gates of the tracker. The mean leakage of an off-grid strong target depends only on the mean spectrum of the block, so that it is not reduced by the transmitter techniques that reshape the data sidelobes, and a null set with half-cell spacing is required. The SNR loss of the filter is set by the singular values of the null set and by the regularization: it is 2.3~dB for the whole region and 0.45~dB for a gate.

With 16-QAM blocks of 512 samples, the gated filter detects a target 26~dB weaker than an off-grid strong target with a probability of 0.88, whereas the MF, receive windows, reciprocal filters and a CNN do not exceed 0.06; at a false alarm probability of $10^{-4}$ it loses 2.1~dB, against 3.0~dB for CLEAN-6. Over 16 to 64 coherent blocks, it detects targets 7 to 11~dB weaker than the MF with windows and, for an extended strong target, 8.5~dB weaker than the cancellation, which is better for a point strong target; SIC followed by the gated filter is close to the best receiver in both cases. For an extended strong target, its performance does not depend on the number of scatterers, if the weak target is more than about one cell, i.e., 19.5~m, from the near edge of the strong one; at 400~MHz a cell is 0.375~m, but the filter costs about 50 times more and a vehicle spans several cells. The filter works in a closed loop with an $\alpha$-$\beta$ tracker, and a projected maximum-likelihood stage reaches the CRB beyond two cells.

Future work will address the validation with measured vehicle responses, the inclusion of strong clutter in the null set, and the extension to multiple antennas, where the null set can also include the angle.

\section*{Acknowledgment}
During the preparation of this manuscript, the authors used AI for language refinement. Specifically, the tool was used solely to improve clarity, grammar, and sentence-level phrasing of draft text written by the authors. All AI-assisted text was reviewed, edited, and verified by the authors, who take full responsibility for the accuracy and integrity of the final manuscript.

\bibliographystyle{IEEEtran}
\bibliography{references}
\end{document}